\documentclass[11pt]{article}

\usepackage[T1]{fontenc}
\usepackage[utf8]{inputenc}
\usepackage{amsmath,amssymb}
\usepackage{graphicx}
\usepackage{booktabs}
\usepackage{array}
\usepackage{float}
\usepackage{placeins}
\usepackage{algorithm}
\usepackage{algpseudocode}
\usepackage{tikz}
\usepackage[numbers,sort&compress]{natbib}
\usepackage{url}
\usepackage[hidelinks]{hyperref}

\usetikzlibrary{arrows.meta,positioning,shapes.geometric,fit,calc,backgrounds}
\newcolumntype{P}[1]{>{\raggedright\arraybackslash}p{#1}}

\tikzset{
  hybridbox/.style={draw,rounded corners=2pt,align=center,font=\footnotesize,
                    inner sep=4pt,minimum height=9mm,text width=3.4cm},
  hybriddecision/.style={draw,diamond,aspect=2.2,align=center,font=\footnotesize,
                         inner sep=1.5pt,text width=2.7cm},
  hybridarrow/.style={-{Stealth[length=2.2mm]},thick},
  hybridlabel/.style={font=\scriptsize,fill=white,inner sep=1pt}
}

\title{A Hybrid AI Architecture for Cardiac Arrest Early Warning Using Multimodal Foundation Model Embeddings and Clinical Agents}
\author{Abrar Shahriar$^{1}$, Qurat Ul Ain Mastoi$^{1}$\thanks{Corresponding author: qurat-ul-ain.mastoi@uwe.ac.uk},\\
Khoa Phung$^{1}$, and Muhammad Aslam Jarwar$^{2}$\\[0.75ex]
\small\parbox{0.9\textwidth}{\centering
$^{1}$ School of Computing and Creative Technologies, University of the West of England, Bristol, BS16 1QY, United Kingdom\\
$^{2}$ School of Computing and Digital Technologies, Sheffield Hallam University, Sheffield, S1 1WB, United Kingdom}\\[0.5ex]
\small \texttt{abrar2.shahriar@live.uwe.ac.uk}\\
\small \texttt{qurat-ul-ain.mastoi@uwe.ac.uk}\\
\small \texttt{khoa.phung@uwe.ac.uk}\\
\small \texttt{a.jarwar@shu.ac.uk}}
\date{}
\begin{document}
\maketitle

\begin{abstract}
  Early warning of cardiac arrest remains a critical challenge in continuous patient monitoring. To address this challenge, this study proposes a hybrid artificial intelligence architecture comprising three integrated components: a learned multimodal risk model, deterministic clinical rules, and autonomous monitoring agents. The predictive branch analyzes electrocardiography (ECG), photoplethysmography (PPG), arterial blood pressure, and heart rate signals. Within this branch, engineered physiological features are fused with embeddings derived from the ECG-FM and PaPaGei-S foundation models. A Wav2Arrest-based temporal network subsequently estimates the probability of arrest at 1, 6, and 24-hour horizons, in addition to the time to event. Concurrently, a rule-based branch computes the National Early Warning Score 2 (NEWS2), physiological trend scores, and predefined escalation criteria. A decision agent reconciles the outputs of both branches, documents the evidence underlying each alert, and enforces cooldown policies to mitigate alarm fatigue. Alerts are subsequently disseminated to the bedside interface, to authorised clinicians, and to the patient's designated next of kin through a secure mobile messaging channel. Conversational components facilitate explanation and system access; however, they exert no influence on risk estimation. The technical feasibility of the architecture was evaluated using a synthetic cohort of 60 patients encompassing 28 arrest events. Under these controlled conditions, the predictive branch attained an area under the receiver operating characteristic curve (AUROC) of 0.891 at the 6-hour horizon. Furthermore, the first true alert preceded the arrest event by 21.7 hours. To assess generalisability, a transfer stress test was conducted on the Sudden Cardiac Death Holter Database. The results indicated that the synthetically trained model failed to generalise to real-world ECG recordings. Models retrained on 20 Holter patients retained a modest predictive signal at the 1-hour horizon, attributable primarily to engineered heart-rate features. Nevertheless, these models exhibited no reliable discriminative performance at the 6-hour horizon. Moreover, identity probing revealed that the learned representations encoded patient-specific information. Consequently, this work contributes a transparent research architecture and implementation framework, rather than a clinically validated early warning system.\end{abstract}


\section{Introduction}\label{sec:intro}

In-hospital cardiac arrest can be preceded by measurable changes in haemodynamic
state, creating an opportunity for risk estimation from continuous bedside
monitoring. Wav2Arrest and its successor established a useful framework for this
task by combining learned waveform representations, temporal aggregation, time
to event targets, and evaluation at the patient level
\cite{kataria2025wav2arrest,kataria2025wav2arrest2}. A prediction model alone,
however, does not provide a complete warning system. Continuous operation also
requires signal quality checks, clinical rules, alert timing, event records, user
routing, and a clear account of why each warning was issued.

This study therefore treats early warning as a Hybrid AI problem. Here, Hybrid AI
means that a learned temporal model and deterministic clinical rules contribute
separate evidence to one decision service. The intended setting is a monitored
general ward or step-down unit: bedside monitors provide continuous ECG, PPG, and
arterial pressure, NEWS2 is already collected in routine practice, and remote
delivery is an auxiliary channel for clinicians who are not at the bedside. The
learned branch estimates risk from multimodal waveform history. The rule branch
calculates NEWS2 and measures recent changes in autonomic, respiratory, and
perfusion signals. The decision service combines these outputs, applies refractory
intervals and rule-specific cooldowns, stores a complete warning record, and sends
the warning through local and remote interfaces. Throughout this paper the term
agent denotes a deterministic software service with a fixed, auditable behaviour;
no component of the architecture is a large language model, and language models
have no authority to raise or suppress a clinical warning.

The contribution is an auditable system design that specifies how waveform
processing, learned risk estimates, deterministic rules, warning authority, event
logging, and message routing fit together. It is not a new foundation encoder or
a claim that combining existing encoders and rules improves clinical outcomes.
The learned-only, rule-only, and combined replay tests exercise selected decision
mechanics on synthetic data; they do not establish the benefit of the integrated
system in a hospital. The separate Holter analysis is a transfer stress test
with a different event endpoint and missing haemodynamic modalities. Accordingly,
the experiments support implementation feasibility for selected components,
not prospective validation or clinical effectiveness.

\section{Related work}

\subsection{Prediction from heart rate variability and electrocardiography}

Early work on sudden cardiac death prediction relied mainly on short segments of
heart rate variability or electrocardiography from the MIT BIH Sudden Cardiac
Death Holter Database and the Normal Sinus Rhythm Database. Studies combined
engineered HRV or ECG features with classical classifiers. Examples include
wavelet and nonlinear indices
\cite{acharya2015index}; complexity and recurrence measures from HRV
\cite{acharya2015complexity}; nonlinear time-frequency analysis
\cite{ebrahimzadeh2014}; and HRV feature selection \cite{ebrahimzadeh2019}.
Other work examined ECG morphology \cite{murugappan2020}, time-domain features
\cite{murugappan2015}, optimal HRV features \cite{murukesan2014}, wavelet
homogeneity \cite{amezquita2018}, entropy and linear HRV features \cite{shi2020},
or multi-domain HRV fusion \cite{yang2023}.
Several studies reported high accuracy within a few minutes of arrest. For
example, Ebrahimzadeh et al. reported accuracy from 99.73\% one minute before
the event to 83.96\% four minutes before the event
\cite{ebrahimzadeh2014}. Martinez-Alanis et al. used heart rate variability and
heartprint indices from 1000 beats and reported areas under the receiver operating
characteristic curve from 0.80 to 0.86 \cite{martinez2020}. Panjaitan et al. later
applied a one-dimensional convolutional network to heart rate variability features
and reported mean accuracy of 99.30\% \cite{panjaitan2023}.

These results show that heart rate variability and electrocardiographic structure
contain information near the event. Their clinical meaning is limited, however,
because many studies reuse the same small public cohorts and evaluate windows
drawn from closely related recordings. Kolk et al. report substantial
heterogeneity across ventricular-arrhythmia studies \cite{kolk2023}. Reviews of
sudden-death prediction have likewise discussed external-validation and
generalisability limits \cite{holmstrom2023}; systematic-review evidence continues
to highlight limitations in ECG-based prediction \cite{ghasad2025}.

More recent work learns risk directly from the complete 12 lead
electrocardiogram. Holmström et al. trained a deep model using cases identified in
Oregon and validated it in a separate California cohort. The model achieved an
AUROC of 0.889 in the internal test set and 0.820 in external validation, exceeding
a conventional electrocardiographic risk score \cite{holmstrom2024}. Obermeyer et
al. trained on a much larger Swedish population and validated the model in the
United States and Taiwan. Their model identified 2.2\% of patients as high
risk, with an annual sudden cardiac death rate of 7.0\%, and most of these
patients were not identified by reduced left ventricular ejection fraction
\cite{obermeyer2026}. EIANet also used an electrocardiogram obtained at emergency
department triage to predict cardiac arrest and included external validation
\cite{lu2025}. These models address longer term risk from a standard clinical
electrocardiogram. They differ from continuous warning systems that aim to detect
physiological change over the hours before arrest.

\subsection{Early warning from vital signs and health records}

A separate body of work predicts in-hospital cardiac arrest from vital signs,
laboratory results, and electronic health records. Kwon et al. developed a
recurrent model using 52,131 admissions. It achieved an AUROC of 0.850 and an area
under the precision recall curve of 0.044, compared with 0.603 and 0.003 for the
modified early warning score \cite{kwon2018}. A later study across five hospitals
found that the deep learning early warning score exceeded the modified early
warning score in both internal and external cohorts \cite{lee2021}. DeepCARS was
then assessed prospectively across four hospitals and 55,083 admissions. Its AUROC
for cardiac arrest or unplanned intensive care transfer was 0.869, compared with
0.756 for the modified early warning score and 0.767 for the national early
warning score \cite{cho2023}.

Other studies have added laboratory values, diagnostic codes, or denser temporal
sampling. Ueno et al. evaluated laboratory additions to vital signs \cite{ueno2020},
as did Park and Park \cite{park2025}. Recent work used five-minute vital-sign
sequences from MIMIC-III \cite{li2026}. Deng et al. developed a model for
emergency-department cardiac arrest \cite{deng2024}, while Lee et al. used heart
rate variability derived from continuous intensive-care electrocardiography
\cite{lee2023}. This literature has stronger multicentre and prospective evidence
than most waveform studies. It also shows why precision must be reported with
discrimination: cardiac arrest is rare, so a high AUROC can still produce many
false alerts.

\subsection{Continuous waveforms and foundation models}

Wav2Arrest is the closest architectural precedent for the present study. It uses a
pretrained photoplethysmography encoder and a sequential aggregation network to
predict arrest from continuous intensive care waveforms. Its best model achieved a
mean AUROC of 0.79 across the 24 hours before arrest and reached 0.82 one hour
before the event \cite{kataria2025wav2arrest}. Wav2Arrest 2.0 added time-to-event
learning, removal of patient identity information, and alignment with estimated
laboratory values \cite{kataria2025wav2arrest2}. The identity analysis is
important because a model can appear accurate by recognising patients or stable
differences between them rather than learning a change that precedes arrest.

Foundation models make this approach possible by providing reusable waveform
representations. ECG-FM is an open electrocardiography model trained with masking
and contrastive objectives on large collections of electrocardiograms
\cite{mckeen2025}. PaPaGei provides open representations for optical physiological
signals \cite{pillai2024}. Other photoplethysmography encoders include GPT-PPG
\cite{chen2025gpt}, SiamQuality \cite{hu2024siam}, and Pulse-PPG
\cite{saha2025pulse}. Abbaspourazad et al. describe large-scale training of
foundation models for wearable biosignals \cite{abbaspourazad2023}. These encoders
reduce the need to train a waveform model from the beginning, but their value for arrest
prediction still depends on suitable event data and strict evaluation at the
patient level.

\subsection{Wearable detection of cardiac arrest}

Wearable photoplethysmography has also been studied for detecting arrest after the
loss of pulse has begun. The DETECT programme developed a wrist-based method using
patients with induced circulatory arrest \cite{edgar2024}. Later prospective
studies evaluated shockable events during planned procedures
\cite{edgar2026shockable} and nonshockable events during withdrawal of life
sustaining treatment \cite{edgar2026nonshockable}. A consumer smartwatch system used
photoplethysmography and motion data to detect loss of pulse while limiting false
emergency calls during everyday use \cite{shah2025}.

These studies support the use of wrist photoplethysmography for detection, but
they address a different clinical task. They identify an arrest that is already
occurring, whereas the present work estimates risk several hours in advance.
Current evidence therefore supports reliable detection more strongly than advance
prediction from wearable signals.

Table~\ref{tab:taskcomparison} separates these objectives and summarises selected
representative cohorts. The reported sample sizes and metrics are not directly
comparable: studies use different event definitions, sampling units, lead times,
case-control ratios, and validation designs.

\begin{table}[H]
\centering
\scriptsize
\caption{Clinical task and evaluation differences in selected cardiac arrest and sudden-death studies. Cohort units and endpoints differ across studies; the table is descriptive, not a head-to-head performance comparison.}
\label{tab:taskcomparison}
\resizebox{\linewidth}{!}{%
\begin{tabular}{P{2.8cm}P{3.5cm}P{5.1cm}P{4.3cm}}
\toprule
Task & Typical input and endpoint & Representative cohort and evaluation & Relevance and limitation \\
\midrule
Longer-term sudden cardiac death risk & Standard 12-lead ECG; case-control risk assessment over years & Internal cohort of 2792 and external cohort of 1043; AUROC 0.889 internal and 0.820 external \cite{holmstrom2024} & External validation is reported, but the outcome and timescale differ from continuous ward warning. \\
Ward early warning from observations/EHR & Intermittent vital signs and clinical records; IHCA or deterioration within a warning horizon & Retrospective study of 52,131 admissions across two hospitals \cite{kwon2018}; prospective DeepCARS study of 55,083 admissions at four hospitals \cite{cho2023} & Stronger clinical-setting evidence, but not a continuous multimodal waveform comparison. \\
Continuous pre-arrest waveform prediction & Continuous ICU PPG; risk before clinically adjudicated cardiac arrest & Wav2Arrest used 200 arrest cases and reported mean AUROC 0.79 across 24 hours \cite{kataria2025wav2arrest} & Closest waveform precedent; results do not establish transfer to the present synthetic-to-Holter setting. \\
VF-onset prediction from Holter ECG & ECG-derived rate features/representations; time to database-listed VF onset & The Sudden Cardiac Death Holter Database has 23 records \cite{goldberger2000}, of which 20 have a listed VF onset \cite{greenwald1986}; the present analysis uses those 20 records & VF onset is not equivalent to clinically adjudicated in-hospital cardiac arrest; database beat annotations are incomplete. \\
Arrest detection after circulatory arrest begins & Wrist PPG; detection of induced loss of circulation & Prospective multicentre DETECT-1 enrolled 306 patients, of whom 291 were included in analysis \cite{edgar2024} & Detection after onset is a different task from forecasting arrest hours in advance. \\
\bottomrule
\end{tabular}%
}
\end{table}

\subsection{Position of the present study}

The literature spans several distinct aims: longer term risk assessment from a
standard electrocardiogram, early warning from vital signs and health records,
pre-arrest prediction from continuous waveforms, VF-onset prediction, and arrest
detection after circulatory failure has begun. Reviews consistently
identify small reused datasets, limited external validation, and the absence of
multiple physiological signals as major limits
\cite{he2026}. The present study addresses the
continuous warning setting with a Hybrid AI architecture. It combines
electrocardiography, photoplethysmography, arterial pressure, and vital signs with
clinical scoring, event logging, and alert routing. The design uses open foundation
model encoders, enforces patient-level separation, and reports a controlled
synthetic demonstration together with a negative real data transfer test. Its
purpose is to specify and examine the full architecture without treating
performance on a small public cohort as evidence of clinical readiness.

\section{Methods}

\subsection{System overview}

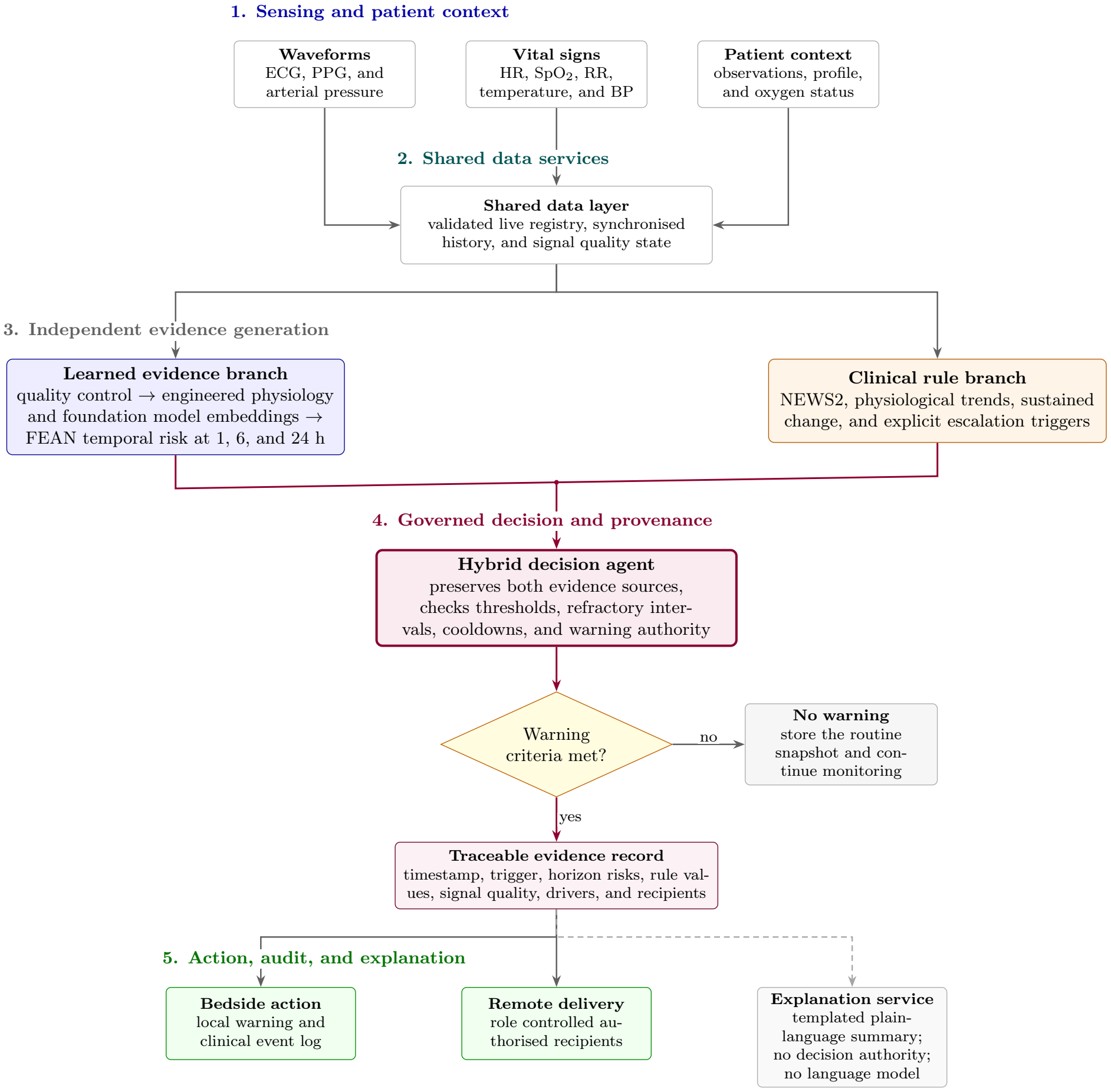
\begin{figure}[H]
\centering
\resizebox{0.98\textwidth}{!}{%
\begin{tikzpicture}[
  node distance=7mm and 9mm,
  card/.style={draw=gray!65,rounded corners=2.5pt,fill=white,align=center,
               font=\scriptsize,minimum height=12mm,text width=3.05cm,inner sep=3pt},
  icon/.style={font=\Large,inner sep=0pt},
  branch/.style={draw,rounded corners=3pt,align=center,font=\footnotesize,
                 minimum height=15mm,text width=5.8cm,inner sep=4pt},
  decisioncard/.style={draw=purple!70!black,very thick,rounded corners=3pt,
                       fill=purple!8,align=center,font=\footnotesize,
                       minimum height=15mm,text width=6.2cm,inner sep=4pt},
  output/.style={draw=green!55!black,rounded corners=2.5pt,fill=green!6,
                 align=center,font=\scriptsize,minimum height=13mm,
                 text width=3.2cm,inner sep=3pt},
  flow/.style={-{Stealth[length=2.1mm]},line width=0.75pt,draw=gray!75!black},
  evidence/.style={-{Stealth[length=2.1mm]},line width=0.9pt,draw=purple!75!black},
  evidencejoin/.style={line width=0.9pt,draw=purple!75!black},
  optional/.style={-{Stealth[length=2mm]},densely dashed,line width=0.7pt,draw=gray!70},
  layerlabel/.style={font=\bfseries\footnotesize,anchor=west,
                     fill=white,inner sep=1pt}
]

\node[card] (waveforms) {\textbf{Waveforms}\\ECG, PPG, and arterial pressure};
\node[card,right=of waveforms] (vitals) {\textbf{Vital signs}\\HR, SpO$_2$, RR, temperature, and BP};
\node[card,right=of vitals] (context) {\textbf{Patient context}\\observations, profile, and oxygen status};

\node[card,below=14mm of vitals,text width=5.4cm,minimum height=14mm] (registry)
  {\textbf{Shared data layer}\\validated live registry, synchronised history, and signal quality state};

\node[branch,below left=17mm and 10mm of registry,fill=blue!7,draw=blue!55!black] (learned)
  {\textbf{Learned evidence branch}\\quality control $\rightarrow$ engineered physiology and foundation model embeddings $\rightarrow$ FEAN temporal risk at 1, 6, and 24 h};
\node[branch,below right=17mm and 10mm of registry,fill=orange!9,draw=orange!70!black] (rules)
  {\textbf{Clinical rule branch}\\NEWS2, physiological trends, sustained change, and explicit escalation triggers};

\coordinate (evidmid) at ($(learned.south)!0.5!(rules.south)$);
\coordinate (evidencehub) at ([yshift=-6mm]evidmid);
\node[decisioncard,below=18mm of evidmid] (decision)
  {\textbf{Hybrid decision agent}\\preserves both evidence sources, checks thresholds, refractory intervals, cooldowns, and warning authority};
\node[hybriddecision,fill=yellow!15,draw=orange!75!black,below=8mm of decision,
      text width=2.5cm] (warning) {Warning criteria met?};
\node[card,right=13mm of warning,text width=3.25cm,fill=gray!7] (routine)
  {\textbf{No warning}\\store the routine snapshot and continue monitoring};
\node[card,below=8mm of warning,text width=5.6cm,fill=purple!5,draw=purple!55!black] (record)
  {\textbf{Traceable evidence record}\\timestamp, trigger, horizon risks, rule values, signal quality, drivers, and recipients};

\node[output,below left=14mm and 7mm of record] (bedside)
  {\textbf{Bedside action}\\local warning and clinical event log};
\node[output,below=14mm of record] (remote)
  {\textbf{Remote delivery}\\role controlled authorised recipients};
\node[output,below right=14mm and 7mm of record,fill=gray!5,draw=gray!65] (explain)
  {\textbf{Explanation service}\\templated plain-language summary; no decision authority; no language model};

\draw[flow] (waveforms.south) |- (registry.west);
\draw[flow] (vitals.south) -- (registry.north);
\draw[flow] (context.south) |- (registry.east);
\draw[flow] (registry.south) -- ++(0,-5mm) -| (learned.north);
\draw[flow] (registry.south) -- ++(0,-5mm) -| (rules.north);
\draw[evidencejoin] (learned.south) -- ++(0,-6mm) -- (evidencehub);
\draw[evidencejoin] (rules.south) -- ++(0,-6mm) -- (evidencehub);
\fill[purple!75!black] (evidencehub) circle (1.2pt);
\draw[evidence] (evidencehub) -- (decision.north);
\draw[evidence] (decision.south) -- (warning.north);
\draw[evidence] (warning.south) -- node[hybridlabel,right]{yes} (record.north);
\draw[flow] (warning.east) -- node[hybridlabel,above]{no} (routine.west);
\draw[flow] (record.south) -- ++(0,-5mm) -| (bedside.north);
\draw[flow] (record.south) -- (remote.north);
\draw[optional] (record.south) -- ++(0,-5mm) -| (explain.north);

\node[layerlabel,text=blue!65!black]
  at ([xshift=-1mm,yshift=5mm]waveforms.north west) {1. Sensing and patient context};
\node[layerlabel,text=teal!65!black]
  at ([xshift=-1mm,yshift=5mm]registry.north west) {2. Shared data services};
\node[layerlabel,text=gray!75!black]
  at ([xshift=-1mm,yshift=5mm]learned.north west) {3. Independent evidence generation};
\node[layerlabel,text=purple!70!black]
  at ([xshift=-1mm,yshift=5mm]decision.north west) {4. Governed decision and provenance};
\node[layerlabel,text=green!45!black]
  at ([xshift=-1mm,yshift=5mm]bedside.north west) {5. Action, audit, and explanation};
\end{tikzpicture}%
}
\caption{Layered Hybrid AI early warning architecture. Multimodal signals and
patient context enter a shared data layer before independent learned and clinical
rule branches generate evidence. The decision agent alone applies warning policy
and creates a traceable record. Bedside and remote delivery use that record, while
the explanation service remains outside the decision path.}
\label{fig:flow}
\end{figure}

\begin{figure}[H]
\centering
\resizebox{0.92\textwidth}{!}{%
\begin{tikzpicture}[
  node distance=7mm and 7mm,
  signal/.style={draw=blue!45!black,rounded corners=2.5pt,fill=blue!4,
                 align=center,font=\scriptsize,minimum height=12mm,
                 text width=2.65cm,inner sep=3pt},
  representation/.style={draw=cyan!55!black,rounded corners=2.5pt,fill=cyan!5,
                         align=center,font=\scriptsize,minimum height=13mm,
                         text width=2.75cm,inner sep=3pt},
  process/.style={draw=gray!65,rounded corners=3pt,fill=white,align=center,
                  font=\footnotesize,minimum height=14mm,text width=6.5cm,
                  inner sep=4pt},
  model/.style={draw=purple!65!black,rounded corners=3pt,fill=purple!6,
                align=center,font=\footnotesize,minimum height=14mm,
                text width=6.5cm,inner sep=4pt},
  result/.style={draw=green!55!black,rounded corners=3pt,fill=green!5,
                 align=center,font=\footnotesize,minimum height=14mm,
                 text width=6.5cm,inner sep=4pt},
  flow2/.style={-{Stealth[length=2.1mm]},line width=0.8pt,draw=gray!75!black},
  bus/.style={line width=0.8pt,draw=gray!75!black},
  merge/.style={line width=0.9pt,draw=purple!70!black},
  layer2label/.style={font=\bfseries\footnotesize,anchor=west,
                      fill=white,inner sep=1pt}
]

\node[signal] (ecgin) {\textbf{ECG}\\monitor waveform};
\node[signal,right=of ecgin] (ppgin) {\textbf{PPG}\\optical pulse waveform};
\node[signal,right=of ppgin] (abpin) {\textbf{ABP}\\arterial pressure waveform};
\node[signal,right=of abpin] (vitalin) {\textbf{Vital signs}\\HR, SpO$_2$, RR, temperature, and BP};

\coordinate (inputmid) at ($(ppgin.south)!0.5!(abpin.south)$);
\coordinate (inputhub) at ($(inputmid |- vitalin.south)+(0,-6mm)$);
\node[process,below=12mm of inputhub] (preprocess)
  {\textbf{Synchronisation and quality control}\\resampling, artefact screening, 30 s segments, and aligned 5 min windows};

\node[representation,below=19mm of preprocess,xshift=-5.1cm] (vitals)
  {\textbf{Vital sign block}\\7 current and contextual features};
\node[representation,below=19mm of preprocess,xshift=-1.7cm] (engineered)
  {\textbf{Engineered physiology}\\10 HRV, pressure, trend, and quality features};
\node[representation,below=19mm of preprocess,xshift=1.7cm,draw=blue!55!black,fill=blue!5] (ecgfm)
  {\textbf{ECG-FM}\\768 dimensional frozen embedding};
\node[representation,below=19mm of preprocess,xshift=5.1cm,draw=blue!55!black,fill=blue!5] (papagei)
  {\textbf{PaPaGei-S}\\512 dimensional frozen embedding};

\coordinate (fusionhub) at ($(preprocess.south |- engineered.south)+(0,-9mm)$);
\node[model,below=13mm of fusionhub] (fusion)
  {\textbf{Mask aware multimodal fusion}\\concatenation or projected gated, attention, and static weighted alternatives};
\node[model,below=of fusion] (temporal)
  {\textbf{FEAN temporal model}\\projection, bidirectional LSTM, and masked attention over 72 windows or 6 h};

\node[process,below=of temporal,draw=orange!65!black,fill=yellow!8] (heads)
  {\textbf{Prediction heads}\\risk within 1, 6, and 24 h together with normalised time-to-event};
\node[result,below=of heads] (replay)
  {\textbf{Chronological alert replay}\\6 h risk threshold, 60 min refractory interval, and warning timestamp};
\node[process,below=of replay] (evaluation)
  {\textbf{Patient level technical evaluation}\\AUROC, AUPRC, Brier score, calibration, lead time, and alerts per patient day};

\draw[bus] (ecgin.south |- inputhub) -- (vitalin.south |- inputhub);
\draw[bus] (ecgin.south) -- (ecgin.south |- inputhub);
\draw[bus] (ppgin.south) -- (ppgin.south |- inputhub);
\draw[bus] (abpin.south) -- (abpin.south |- inputhub);
\draw[bus] (vitalin.south) -- (vitalin.south |- inputhub);
\fill[gray!75!black] (inputhub) circle (1.1pt);
\draw[flow2] (inputhub) -- (preprocess.north);

\coordinate (distmid) at ([yshift=-7mm]preprocess.south);
\draw[flow2] (preprocess.south) -- (distmid);
\draw[bus] ([xshift=-5.1cm]distmid) -- ([xshift=5.1cm]distmid);
\draw[flow2] ([xshift=-5.1cm]distmid) -- (vitals.north);
\draw[flow2] ([xshift=-1.7cm]distmid) -- (engineered.north);
\draw[flow2] ([xshift=1.7cm]distmid) -- (ecgfm.north);
\draw[flow2] ([xshift=5.1cm]distmid) -- (papagei.north);

\draw[merge] (vitals.south |- fusionhub) -- (papagei.south |- fusionhub);
\draw[merge] (vitals.south) -- (vitals.south |- fusionhub);
\draw[merge] (engineered.south) -- (engineered.south |- fusionhub);
\draw[merge] (ecgfm.south) -- (ecgfm.south |- fusionhub);
\draw[merge] (papagei.south) -- (papagei.south |- fusionhub);
\fill[purple!70!black] (fusionhub) circle (1.2pt);
\draw[flow2,draw=purple!70!black] (fusionhub) -- (fusion.north);
\draw[flow2,draw=purple!70!black] (fusion.south) -- (temporal.north);
\draw[flow2] (temporal.south) -- (heads.north);
\draw[flow2] (heads.south) -- (replay.north);
\draw[flow2] (replay.south) -- (evaluation.north);

\node[layer2label,text=blue!65!black]
  at ([xshift=-1mm,yshift=5mm]ecgin.north west) {1. Multimodal bedside signals};
\node[layer2label,text=teal!65!black]
  at ([xshift=-1mm,yshift=5mm]preprocess.north west) {2. Quality control and windowing};
\node[layer2label,text=cyan!55!black]
  at ([xshift=-1mm,yshift=5mm]vitals.north west) {3. Window level representations};
\node[layer2label,text=purple!70!black]
  at ([xshift=-1mm,yshift=5mm]fusion.north west) {4. Fusion and temporal inference};
\node[layer2label,text=green!45!black]
  at ([xshift=-1mm,yshift=5mm]heads.north west) {5. Risk output, replay, and evaluation};
\end{tikzpicture}%
}
\caption{Layered multimodal predictive branch. Synchronised ECG, PPG, arterial
pressure, and vital signs are converted into vital sign features, engineered
physiology, ECG-FM embeddings, and PaPaGei-S embeddings. Mask aware fusion creates
the window representation processed by FEAN before horizon specific prediction,
chronological alert replay, and patient-level technical evaluation.}
\label{fig:model_flow}
\end{figure}
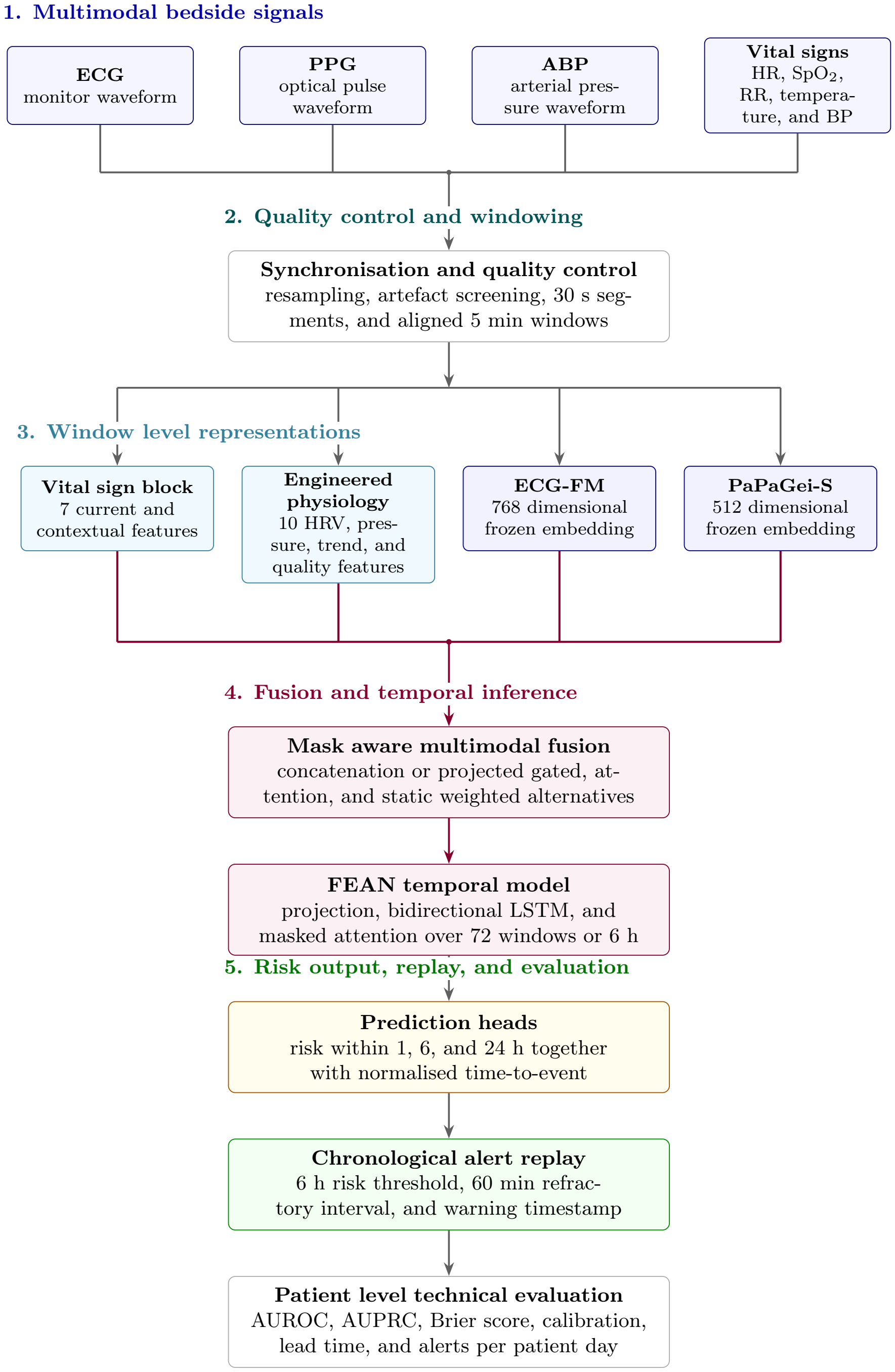

Figure~\ref{fig:flow} presents the complete Hybrid AI architecture, while
Figure~\ref{fig:model_flow} details the multimodal predictive branch. Live waveform
and vital sign data enter a shared registry and a patient history store. The
learned branch creates engineered features and foundation model representations,
then applies a feature extraction and aggregation network (FEAN) based on
the Wav2Arrest temporal design to estimate risk at 1, 6, and 24 hours and
time-to-event. The rule branch calculates NEWS2, recent physiological trends, and
an exploratory deterioration score. A single decision agent evaluates both
branches, applies independent cooldown rules, and creates one evidence record for
each warning. The record is stored locally and delivered to the bedside interface
and authorised Telegram users. Conversational services may explain the stored
evidence, but they cannot create, cancel, or change a warning.

\subsection{Synthetic cohort generation}

The synthetic cohort provides physiologically coupled monitor signals for testing
every stage of the pipeline with controlled inputs. Electrocardiographic beats are
formed from Gaussian representations of the P wave, QRS complex, and T wave,
following the dynamical beat construction of McSharry and colleagues
\cite{mcsharry2003}. Each
R peak is followed by a photoplethysmographic pulse and an arterial pressure pulse
with a delay determined by pulse transit time. This delay increases as blood
pressure decreases.

The cohort contains 240 simulated patients, with arrest assigned to 122 patients
(seed 42; configured arrest probability 0.5). Stay duration is sampled within
24--96 hours, and case-event times within 12--72 hours after admission. For cases,
a quadratic deterioration ramp is applied over the 6 hours before the event. At
the ramp maximum, heart rate increases by 55 beats per minute, systolic and
diastolic pressure decrease by 45 and 25 mmHg, respectively, and oxygen saturation
decreases by 12 percentage points; heart-rate variability decreases and pulse
transit time increases. These imposed trajectories are deliberately controlled
and do not represent a fitted physiological or clinical model. Baseline variables,
stay structure, and artefact rates are sampled by the same procedure in cases and
controls. Flatline, saturation, or noise artefacts affect 5\% of stream
windows, and PPG is absent for 10\% of patients. The generator does not
include non-arrest deterioration trajectories, supplemental oxygen treatment, or
alternative deterioration phenotypes. The generation procedure is summarised in
Algorithm~\ref{alg:cohort}; its controlled construction is a limitation on how the
synthetic results should be interpreted.

\begin{algorithm}[H]
\caption{Generation of the synthetic cohort}
\label{alg:cohort}
\begin{algorithmic}[1]
\State \textbf{Input:} patient count $N$, arrest fraction $p$, stay length range, drift interval $D$
\For{each patient $i$ from $1$ to $N$}
    \State sample the stay length and admission time
    \State assign case status with probability $p$ and, for a case, sample the arrest time
    \For{each 5 min window $w$ in the stay}
        \State sample baseline vital signs with physiological variation and noise
        \If{the patient is a case and $w$ occurs within $D$ hours before arrest}
            \State increase heart rate and transit time and decrease pressure and saturation
        \EndIf
        \If{the patient is a case and $w$ occurs after arrest}
            \State mark the window as excluded
        \EndIf
        \State sample a quality state for each stream
    \EndFor
\EndFor
\State \textbf{return} vital sign and event tables
\end{algorithmic}
\end{algorithm}

\subsection{Outcome definition and window labelling}

For the synthetic experiment, the event time is the generator-assigned arrest
timestamp. For each horizon $H \in \{1,6,24\}$ hours, a case window is positive
when the assigned event occurs after the window end and no later than $H$ hours
later; otherwise the current implementation assigns a negative label. Controls
have no arrest event generated during their simulated stay. The generator does
not simulate outcomes after the stay ends or apply horizon-specific censoring to
windows near the episode boundary. Thus, a negative label for a control window is
a non-event label within the simulator, not evidence of a fully observed,
event-free clinical follow-up interval. This is a limitation of the current
synthetic evaluation and requires a censoring-aware analysis before clinical
interpretation. For the Holter stress test, the endpoint is the database-listed
ventricular-fibrillation (VF) onset time, not a clinically adjudicated
in-hospital cardiac-arrest time. A window is labelled by its interval to that onset, and only pre-onset windows are
used. Windows during or after the event and those ending within the final 15
minutes before the event are excluded, as a clinical response may already be
underway. Excluded windows retain a reason code. Algorithm~\ref{alg:labels}
details the synthetic labelling rule; Holter record selection and onset metadata
are summarised in Table~\ref{tab:sddbselection}.

\begin{algorithm}[H]
\caption{Window labelling and exclusion rules}
\label{alg:labels}
\begin{algorithmic}[1]
\For{each patient and each 5 min window}
    \If{the window ends after the arrest time}
        \State exclude the window and set the label to missing \Comment{after arrest}
    \ElsIf{the window ends within 15 min before arrest}
        \State exclude the window and set the label to missing \Comment{response interval}
    \Else
        \For{each horizon $H$ in 1, 6, and 24 h}
            \State assign 1 if time to arrest is at most $H$; otherwise assign 0
        \EndFor
        \State set time-to-event to arrest time minus window end time for case patients
    \EndIf
\EndFor
\end{algorithmic}
\end{algorithm}

\subsection{Signal preprocessing and quality control}

All waveform streams are synchronised at 125 Hz. Linear interpolation is used
when a signal must be sampled at a higher rate and polyphase filtering for
decimation. Each stream is screened for missing data, flatline, saturation, and
poor signal-to-noise ratio by comparing power in the 0.5--12 Hz physiological band
with power in the 30--60 Hz band and checking the fraction of samples pinned at
recording limits. Thirty-second segments are selected deterministically from
each 5-minute window. Encoder inputs are standardised per segment; ECG-FM inputs
are resampled to 500 Hz and divided into 5-second segments, while PaPaGei-S inputs
remain at 125 Hz and are divided into 10-second segments. Their embeddings are
averaged within each 5-minute window. The selected segment position and numerical
quality thresholds are implementation settings and are not varied in this study;
the quality gate itself is not evaluated as a rejection-and-recovery system.
Synthetic development, validation, and test partitions are separated by patient.
For the Holter analysis, folds are grouped by the database subject identifier and
sequence histories are additionally bounded by record and contiguous-span
boundaries.

\begin{algorithm}[H]
\caption{Quality control for an individual signal stream}
\label{alg:gate}
\begin{algorithmic}[1]
\State \textbf{Input:} segment $x$ and sampling rate $f_s$
\If{all samples are missing}
    \State \textbf{return} failure with a missing stream flag
\EndIf
\If{the standard deviation of $x$ is below the flat signal threshold}
    \State \textbf{return} failure with a flat signal flag
\EndIf
\State flag saturation when the pinned sample fraction exceeds its threshold
\State estimate signal power from 0.5 to 12 Hz and noise power from 30 to 60 Hz
\State flag the segment when the signal to noise ratio is below its threshold
\State \textbf{return} pass when no flag is present; otherwise return failure and the flags
\end{algorithmic}
\end{algorithm}

\subsection{Engineered physiological features}

Ten features are derived from each waveform window. Heart rate variability is
represented by mean RR interval, SDNN, and RMSSD. Ectopic burden is defined as the
proportion of premature RR intervals. Additional features include mean arterial
pressure, arterial pressure variability, a quality indicator, and 30 minute
trends in heart rate and systolic pressure. Pulse transit time is estimated for
each beat as the interval between the R peak and the steepest upstroke of the
subsequent photoplethysmographic pulse, and the median interval is retained for the
window. In the synthetic cohort, estimated and true pulse transit times have a
correlation of 0.979.

\begin{algorithm}[H]
\caption{Engineered features for each waveform window}
\label{alg:features}
\begin{algorithmic}[1]
\State detect R peaks in the 30 s electrocardiogram segment
\State calculate mean RR interval, SDNN, RMSSD, and ectopic fraction
\State calculate mean and variability of the arterial pressure waveform
\For{each R peak}
    \State select the photoplethysmogram from 30 to 550 ms after the peak
    \State locate the steepest upstroke within the selected interval
    \State record the delay from the R peak in milliseconds
\EndFor
\State define pulse transit time as the median delay across beats
\State add 30 min trends in heart rate and systolic pressure
\State \textbf{return} the ten engineered features
\end{algorithmic}
\end{algorithm}

\subsection{Foundation model representations}

Two frozen foundation models encode the waveform segments. ECG-FM accepts 12 lead
electrocardiograms sampled at 500 Hz in 5 second segments and produces a 768
dimensional representation. The available monitor lead is assigned to the lead II
position, and the remaining channels are filled with zeros. PaPaGei-S accepts 10
second photoplethysmogram segments sampled at 125 Hz and produces a 512
dimensional representation \cite{mckeen2025,pillai2024}.

For reproducibility, the ECG-FM extractor used code revision 9f926f19 with
fairseq-signals revision f8f0ff1c. Its checkpoint was
\texttt{mimic\_}\allowbreak\texttt{iv\_}\allowbreak\texttt{ecg\_}\allowbreak\texttt{physionet\_}\allowbreak\texttt{pretrained.pt}.\par
The PaPaGei-S extractor used
revision 0c537dad; its checkpoint was \texttt{papagei\_s.pt}. These identifiers
describe the frozen encoders used in this implementation, not a clinical
fine-tuning procedure. Mapping a single monitor lead into one channel of a
12-lead encoder while zero-filling the others is an input-distribution mismatch.
The present study does not compare this adaptation with a single-lead encoder,
and the Holter stress test cannot establish the value of ECG-FM for a clinical
multimodal warning system.

Because the encoders require incompatible Python environments, each extractor is
executed in its own conda environment through a subprocess. Segment embeddings are
cached and then averaged within each 5 minute window. Algorithm~\ref{alg:embed}
summarises the extraction workflow.

\begin{algorithm}[H]
\caption{Extraction of foundation model representations}
\label{alg:embed}
\begin{algorithmic}[1]
\For{each 5 min window}
    \State select the 30 s segment, resample to the encoder rate, and standardise
    \State map the ECG channel to lead II, fill unused leads with zeros, and form 5 s segments
    \State divide the photoplethysmogram into 10 s segments
\EndFor
\For{each encoder in ECG-FM and PaPaGei-S}
    \State run the extractor in its dedicated environment
    \State cache all segment embeddings
\EndFor
\State average segment embeddings within each 5 min window
\end{algorithmic}
\end{algorithm}

\subsection{Temporal risk model}\label{sec:temporal}

The FEAN temporal model follows the temporal design of Wav2Arrest
\cite{kataria2025wav2arrest,kataria2025wav2arrest2}. Each window is
represented by 7 vital sign features, 10 engineered features, 768 ECG features,
and 512 photoplethysmogram features, giving 1297 inputs. The fused vector is
projected to a hidden representation and passed through a two-layer bidirectional
long short-term memory network over the previous 72 windows, corresponding to 6
hours. Variable sequence lengths are handled through packing. Learned attention
with a padding mask produces the context vector used by three risk heads and one
normalised time-to-event head.

Training minimises the sum of weighted binary cross entropy losses across the
three risk horizons, with weights set inversely to class frequency, and mean
squared error for time-to-event among positive windows. The forward calculation
and loss are outlined in Algorithm~\ref{alg:fean}. The principal synthetic model
was trained for 20 epochs with batch size 256 and random seed 42. Validation
experiments used seeds 42, 1, and 2. The horizon heads are separate sigmoid
outputs, with no monotonicity constraint; therefore the predicted 1, 6, and 24
hour probabilities are not guaranteed to be nested, and horizon-consistency was
not evaluated as a separate metric. Detailed optimisation settings and parameter
count should accompany the released training configuration.

The technical comparison also includes three alternatives to direct feature
concatenation. Each modality is first projected separately and combined through a
learned gate, modality attention, or static modality weights. Explicit presence
masks identify unavailable streams. For the Holter analysis, additional FEAN
variants use an adversarial patient identity objective, either alone or with
projected conflicting gradient updates (PCGrad \cite{yu2020pcgrad}). A linear
identity probe is fitted to the
context representation to measure how much patient-specific information remains.
These variants are diagnostic experiments rather than changes to the proposed
decision authority of the Hybrid AI architecture.

The time-to-event head outputs a sigmoid-normalised value
$\widehat{\tau}\in(0,1)$ trained against the target $\tau/24$, where $\tau$ is the
time-to-arrest in hours; the recovered estimate is therefore $24\widehat{\tau}$
hours. Because the target is defined only for windows after which an arrest
actually follows, this head is trained without censoring information and its
output should be read as a conditional estimate for patients who will arrest,
not as a survival estimate. It appears in the evidence record as auxiliary
context and does not create a warning on its own.

A separate slow-risk layer examines longer electrocardiographic markers. QT
interval, T-wave alternans, QRS width, and long-term heart rate variability are
aggregated over 3 hour blocks and scored by logistic regression with
patient-grouped cross-validation. This layer is evaluated independently from the
FEAN warning pathway.

\begin{algorithm}[H]
\caption{FEAN forward calculation and training objective}
\label{alg:fean}
\begin{algorithmic}[1]
\State \textbf{Forward calculation:}
\State project each window vector to the hidden dimension and apply dropout
\State pack the sequences and apply the two-layer bidirectional LSTM
\State calculate attention scores and mask padded positions with minus infinity
\State form the context vector as the attention-weighted mean
\For{each horizon $H$ in 1, 6, and 24 h}
    \State apply the corresponding linear head to obtain the risk logit
\EndFor
\State apply a linear head to obtain the normalised time-to-event logit
\State \textbf{Training objective:}
\State sum weighted binary cross entropy across the three horizons
\State add mean squared error for time-to-event among positive windows
\end{algorithmic}
\end{algorithm}

\paragraph{Mathematical formulation.}
For window $t$, the multimodal input is the concatenation of vital signs
$\mathbf{v}_t$, engineered physiological features $\mathbf{f}_t$, the ECG-FM
representation $\mathbf{e}^{\mathrm{ECG}}_t$, and the PaPaGei-S representation
$\mathbf{e}^{\mathrm{PPG}}_t$:
\begin{equation}
\mathbf{x}_t=
\left[\mathbf{v}_t\,\Vert\,\mathbf{f}_t\,\Vert\,
\mathbf{e}^{\mathrm{ECG}}_t\,\Vert\,
\mathbf{e}^{\mathrm{PPG}}_t\right]\in\mathbb{R}^{1297},
\end{equation}
where $\Vert$ denotes concatenation. In the alternative fusion experiments, this
operation is replaced by the corresponding gated, attention based, or statically
weighted fusion function while retaining the modality presence masks.

The input projection and bidirectional temporal encoding are
\begin{align}
\mathbf{u}_t &= \operatorname{Dropout}
\left(\phi\left(\mathbf{W}_x\mathbf{x}_t+\mathbf{b}_x\right)\right),\\
\mathbf{h}_t &=
\left[\overrightarrow{\mathbf{h}}_t\,\Vert\,
\overleftarrow{\mathbf{h}}_t\right]
=\operatorname{BiLSTM}(\mathbf{u}_{1:T})_t,
\end{align}
where $\phi$ is the projection activation and $T\leq72$ is the available history.
For a sequence mask $m_t\in\{0,1\}$, masked attention is calculated as
\begin{align}
a_t &= \mathbf{w}_a^{\mathsf T}
\tanh\left(\mathbf{W}_a\mathbf{h}_t+\mathbf{b}_a\right),\\
\alpha_t &=
\frac{m_t\exp(a_t)}{\sum_{j=1}^{T}m_j\exp(a_j)},
\qquad
\mathbf{c}=\sum_{t=1}^{T}\alpha_t\mathbf{h}_t.
\end{align}
The context vector $\mathbf{c}$ is shared by the horizon specific risk heads and
the normalised time-to-event head:
\begin{equation}
\widehat{p}_{H}=\sigma\left(\mathbf{w}_{H}^{\mathsf T}\mathbf{c}+b_H\right),
\quad H\in\{1,6,24\},
\qquad
\widehat{\tau}=\sigma\left(\mathbf{w}_{\tau}^{\mathsf T}\mathbf{c}+b_{\tau}\right).
\end{equation}

For a batch of $B$ observations, the joint objective is
\begin{align}
\mathcal{L}={}&
\sum_{H\in\{1,6,24\}}\lambda_H
\left[-\frac{1}{B}\sum_{i=1}^{B}
\left(
\omega_{H,1}y_{i,H}\log\widehat{p}_{i,H}
+\omega_{H,0}(1-y_{i,H})\log(1-\widehat{p}_{i,H})
\right)\right]\nonumber\\
&+\lambda_{\tau}
\frac{\sum_{i=1}^{B}\delta_i
\left(\widehat{\tau}_i-\tau_i\right)^2}
{\sum_{i=1}^{B}\delta_i+\varepsilon},
\end{align}
where $\omega_{H,1}$ and $\omega_{H,0}$ are class weights, $\lambda_H$ and
$\lambda_{\tau}$ control the task contributions, and $\delta_i$ restricts the time
to event loss to observations for which that target is defined.

\subsection{Agent architecture and shared data layer}

The proposed runtime architecture separates data acquisition, evidence generation, decision
making, and message delivery. This separation prevents the communication agents
from changing risk estimates and allows each warning to be traced to the data and
rule that produced it. As defined in Section~\ref{sec:intro}, agent denotes a
deterministic software service with fixed, auditable behaviour; none of the
components is a large language model. Table~\ref{tab:agentroles} defines the
responsibility of each agent. Live values are exchanged through a thread-safe registry. Time ordered
readings, risk scores, and clinical events are stored in SQLite. The registry
supports low-delay decisions, while the database supports trend calculation,
recovery after restart, and retrospective review.

\begin{table}[H]
\centering
\small
\caption{Responsibilities within the proposed Hybrid AI early warning architecture. Throughout the paper agent denotes a deterministic software service; no component is a large language model.}
\label{tab:agentroles}
\resizebox{\textwidth}{!}{%
\begin{tabular}{P{2.6cm}P{4.1cm}P{5.2cm}}
\toprule
Component & Main input & Output and decision authority \\
\midrule
Acquisition agents & ECG, PPG, ABP, vital signs, manual observations & Validated live values; no warning authority \\
Learned evidence agent & Six hours of quality-controlled multimodal history & Risk at 1, 6, and 24 h and time-to-event \\
Rule evidence agent & NEWS2 variables, recent trends, profile, adherence & Composite score, component values, and rule states \\
Decision agent & Learned and rule-based evidence plus cooldown state & One warning decision and one complete evidence record \\
Event logger & Decision record & Persistent risk score and clinical event rows \\
Alert router & Stored warning event and recipient roles & Bedside display and remote warning; no scoring authority \\
Explanation service & Stored evidence and recent observations & Templated plain-language summary; no warning authority; no language model \\
\bottomrule
\end{tabular}
}
\end{table}

Algorithm~\ref{alg:livecycle} shows one live processing cycle. The cycle runs
every 7 seconds when enough data are available and every 2 seconds while the
system is waiting for an adequate history. Waveform prediction is evaluated on 5
minute windows, whereas the faster cycle updates rule evidence, the interface,
and the event state.

\begin{algorithm}[H]
\caption{One live Hybrid AI monitoring cycle}
\label{alg:livecycle}
\begin{algorithmic}[1]
\State \textbf{Input:} live registry, patient history, profile, adherence, agent state
\State read the newest validated waveform and vital sign values
\State append the waveform analysis to the 15 min snapshot buffer
\State query the most recent 15 min of time-ordered readings
\State join readings and waveform snapshots within a 60 s tolerance
\State attach the current patient profile and 24 h medicine adherence
\If{fewer than three valid readings are available}
    \State update the data status and schedule the next cycle after 2 s
    \State \textbf{return}
\EndIf
\State update the 5 min feature window and the 6 h temporal history
\State $prediction \gets$ FEAN risk at 1, 6, and 24 h plus time-to-event
\State $ruleEvidence \gets$ deterministic deterioration assessment
\State store the prediction and rule evidence with a common timestamp
\State $decision \gets$ HybridDecision($prediction$, $ruleEvidence$, $agentState$)
\If{$decision.warning = true$}
    \State persist one clinical event containing all triggering evidence
    \State send the event to the local display and the alert router
\EndIf
\State schedule the next cycle after 7 s
\end{algorithmic}
\end{algorithm}

\subsection{Rule-based evidence branch}

The deterministic branch provides a second, independent source of evidence. It
complements rather than substitutes for the learned model: four of its six
components require ECG- or PPG-derived quantities (RMSSD, perfusion index,
respiratory disagreement, and signal quality), so when both waveforms are missing
only the NEWS2 and SpO$_2$ components remain. NEWS2
\cite{rcp2017news2} is computed from heart rate, systolic pressure, SpO$_2$,
temperature, respiratory rate, and consciousness. Temperature and respiratory
rate come from the routine vital-sign observations, and consciousness is entered
manually by nursing staff as the ACVPU level; all three are part of the manual
observation row in Table~\ref{tab:agentroles}. Supplemental oxygen status is not
generated in the synthetic cohort, so the demonstration uses SpO$_2$ Scale 1;
Scale 2 and the oxygen-supplementation score are not evaluated. In this prototype,
NEWS2 is considered available only when all required observations are present;
missing observations are recorded as unavailable, not imputed as normal. The
synthetic replay has complete generated manual observations, so this missing-input
policy has not itself been tested. A clinical implementation must also account
for oxygen therapy and select the NEWS2 saturation scale from the patient's
documented clinical status.
The branch combines six normalised components $c_i$ with weights $w_i$:
\begin{equation}
S_{rule}=\min\left(100,\operatorname{round}\left[\sum_{i=1}^{6}w_i c_i\right]\right),
\end{equation}
The component weights and trigger thresholds are provisional and unvalidated:
they are implementation placeholders chosen for the architecture demonstration,
and a prospective study must calibrate them before any clinical use. They are
not presented as clinical coefficients.

\begin{table}[H]
\centering
\small
\caption{Components of the deterministic deterioration score. Each component is limited to the interval from 0 to 100.}
\label{tab:rulecomponents}
\begin{tabular}{P{2.7cm}P{7.5cm}c}
\toprule
Component & Calculation & Weight \\
\midrule
NEWS2 trend & For a rising slope $s$ in points per minute, $c=\min(100,200s)$ & 0.25 \\
RMSSD deviation & If percentage change $p<-5$, $c=\min(100,2.5|p|)$ & 0.25 \\
Perfusion index trend & If percentage change $p<-3$, $c=\min(100,5|p|)$ & 0.20 \\
SpO$_2$ trend & For a negative slope $s$ in percentage points per minute, $c=\min(100,100|s|)$ & 0.15 \\
Respiratory disagreement & If PPG and measured respiratory rates differ by more than 4, $c=\min(100,5|\Delta|)$ & 0.10 \\
Signal quality change & If percentage change $p<-10$, $c=\min(100,1.5|p|)$ & 0.05 \\
\bottomrule
\end{tabular}
\end{table}

The rule agent also maintains four explicit trigger states. A high score trigger
requires $S_{rule}\geq75$. A sustained elevation requires at least three stored
scores of 50 or more within 10 minutes. A coupled physiological trigger requires
an RMSSD component of at least 70 and an SpO$_2$ component of at least 50. A NEWS2
trigger occurs at the first crossing of 7 or when the score later rises by at
least 2 points. Each rule has its own 180 second cooldown, so one rule does not
suppress evidence from another rule.

\subsection{Hybrid decision agent}

The decision agent is the only component with authority to create an early
warning. The FEAN 6 hour gate and the four deterministic rules are checked
independently, and all eligible triggers from one cycle are combined into a single
event, so no evidence source is dropped when several fire together.
This design avoids duplicate warnings when learned and rule-based evidence rise at
the same time. A learned warning uses a 60 minute refractory interval. Rule-based
triggers use their 180-second per-rule cooldowns. Time-to-event is included in the
evidence record but does not create an independent warning until a threshold has
been calibrated on suitable clinical data. With a 180-second cooldown, one
persistently firing rule can produce up to 20 events per hour per rule; whether
that alarm burden is acceptable in the intended ward setting is quantified by the
hybrid replay in Section~\ref{sec:hybridreplay}.

\begin{algorithm}[H]
\caption{Hybrid decision agent with one evidence record per warning cycle}
\label{alg:hybriddecision}
\begin{algorithmic}[1]
\State \textbf{Input:} $prediction$, $ruleEvidence$, recent rule history, cooldown state
\State $active \gets [\ ]$
\If{$prediction.risk_{6h}\geq0.5$ and the 60 min learned refractory interval has elapsed}
    \State add learned risk trigger to $active$
\EndIf
\For{each of the four rule conditions, in priority order}
    \If{the rule is eligible and its 180 s cooldown has elapsed}
        \State add the rule trigger and its stated confidence to $active$
    \EndIf
\EndFor
\State update the NEWS2 tracker and all rule histories
\If{$active$ is empty}
    \State \textbf{return} no warning
\EndIf
\State create one evidence record containing every item in $active$
\State attach risk horizons, time-to-event, rule score, components, drivers, and signal quality
\State set only the cooldown keys associated with items in $active$
\State \textbf{return} warning and evidence record
\end{algorithmic}
\end{algorithm}

\begin{figure}[H]
\centering
\resizebox{0.90\textwidth}{!}{%
\begin{tikzpicture}[
  node distance=7mm and 18mm,
  evidencebox/.style={draw,rounded corners=3pt,align=center,font=\footnotesize,
                      minimum height=15mm,text width=5.1cm,inner sep=4pt},
  statebox/.style={draw=gray!65,rounded corners=3pt,fill=gray!5,
                   align=center,font=\footnotesize,minimum height=13mm,
                   text width=5.1cm,inner sep=4pt},
  agentbox/.style={draw=purple!65!black,rounded corners=3pt,fill=purple!6,
                   align=center,font=\footnotesize,minimum height=15mm,
                   text width=6.4cm,inner sep=4pt},
  outbox/.style={draw=green!55!black,rounded corners=2.5pt,fill=green!5,
                 align=center,font=\scriptsize,minimum height=13mm,
                 text width=3.35cm,inner sep=3pt},
  decisionflow/.style={-{Stealth[length=2.1mm]},line width=0.8pt,
                       draw=gray!75!black},
  decisionmerge/.style={line width=0.9pt,draw=purple!70!black},
  decisionlabel/.style={font=\bfseries\footnotesize,anchor=west,
                        fill=white,inner sep=1pt}
]

\node[evidencebox,fill=blue!6,draw=blue!55!black] (ml)
  {\textbf{Learned evidence}\\risk at 1, 6, and 24 h, time-to-event, signal quality, and model drivers};
\node[evidencebox,fill=orange!8,draw=orange!70!black,right=of ml] (rule)
  {\textbf{Clinical rule evidence}\\NEWS2, deterioration score, component values, trigger states, and recent history};

\node[statebox,below=13mm of ml] (mlstate)
  {\textbf{Learned warning state}\\risk threshold and 60 min refractory interval};
\node[statebox,below=13mm of rule] (rulestate)
  {\textbf{Rule cooldown state}\\eligibility and a separate 180 s cooldown for each rule key};

\coordinate (statemid) at ($(mlstate.south)!0.5!(rulestate.south)$);
\coordinate (statehub) at ([yshift=-7mm]statemid);
\node[agentbox,below=14mm of statehub] (collect)
  {\textbf{Trigger aggregation}\\collect every eligible learned and deterministic trigger active in the current monitoring cycle};
\node[hybriddecision,fill=yellow!12,draw=orange!75!black,below=8mm of collect,
      text width=2.6cm] (any) {Any eligible trigger?};
\node[statebox,right=16mm of any,text width=3.5cm] (continue)
  {\textbf{No warning}\\update histories and continue monitoring};
\node[agentbox,below=8mm of any,fill=purple!4] (event)
  {\textbf{Create one traceable warning event}\\combine all active triggers with risk horizons, time-to-event, rule evidence, drivers, confidence, and signal quality};

\node[outbox,below left=16mm and 8mm of event] (persist)
  {\textbf{Persist}\\store the complete event before delivery};
\node[outbox,below=16mm of event] (display)
  {\textbf{Bedside display}\\show the warning from the stored record};
\node[outbox,below right=16mm and 8mm of event] (route)
  {\textbf{Remote routing}\\send to authorised role controlled recipients};

\draw[decisionflow] (ml.south) -- (mlstate.north);
\draw[decisionflow] (rule.south) -- (rulestate.north);
\draw[decisionmerge] (mlstate.south |- statehub) -- (rulestate.south |- statehub);
\draw[decisionmerge] (mlstate.south) -- (mlstate.south |- statehub);
\draw[decisionmerge] (rulestate.south) -- (rulestate.south |- statehub);
\fill[purple!70!black] (statehub) circle (1.2pt);
\draw[decisionflow,draw=purple!70!black] (statehub) -- (collect.north);
\draw[decisionflow,draw=purple!70!black] (collect.south) -- (any.north);
\draw[decisionflow] (any.east) -- node[hybridlabel,above]{no} (continue.west);
\draw[decisionflow,draw=purple!70!black] (any.south) -- node[hybridlabel,right]{yes} (event.north);

\coordinate (outputhub) at ([yshift=-7mm]event.south);
\draw[decisionflow,draw=green!55!black] (event.south) -- (outputhub);
\draw[decisionmerge,draw=green!55!black] (persist.north |- outputhub) -- (route.north |- outputhub);
\draw[decisionflow,draw=green!55!black] (persist.north |- outputhub) -- (persist.north);
\draw[decisionflow,draw=green!55!black] (display.north |- outputhub) -- (display.north);
\draw[decisionflow,draw=green!55!black] (route.north |- outputhub) -- (route.north);

\node[decisionlabel,text=blue!65!black]
  at ([xshift=-1mm,yshift=5mm]ml.north west) {1. Independent evidence sources};
\node[decisionlabel,text=gray!70!black]
  at ([xshift=-1mm,yshift=5mm]mlstate.north west) {2. Timing policy and eligibility state};
\node[decisionlabel,text=purple!70!black]
  at ([xshift=-1mm,yshift=5mm]collect.north west) {3. Trigger aggregation and warning authority};
\node[decisionlabel,text=green!45!black]
  at ([xshift=-1mm,yshift=5mm]persist.north west) {4. Persistence and authorised delivery};
\end{tikzpicture}%
}
\caption{Layered decision flow for the Hybrid AI agent. Learned and clinical rule
evidence retain independent timing policies before eligible triggers are aggregated.
The decision agent creates at most one traceable event per cycle, stores it before
delivery, and uses the same record for bedside display and authorised remote routing.}
\label{fig:hybriddecision}
\end{figure}
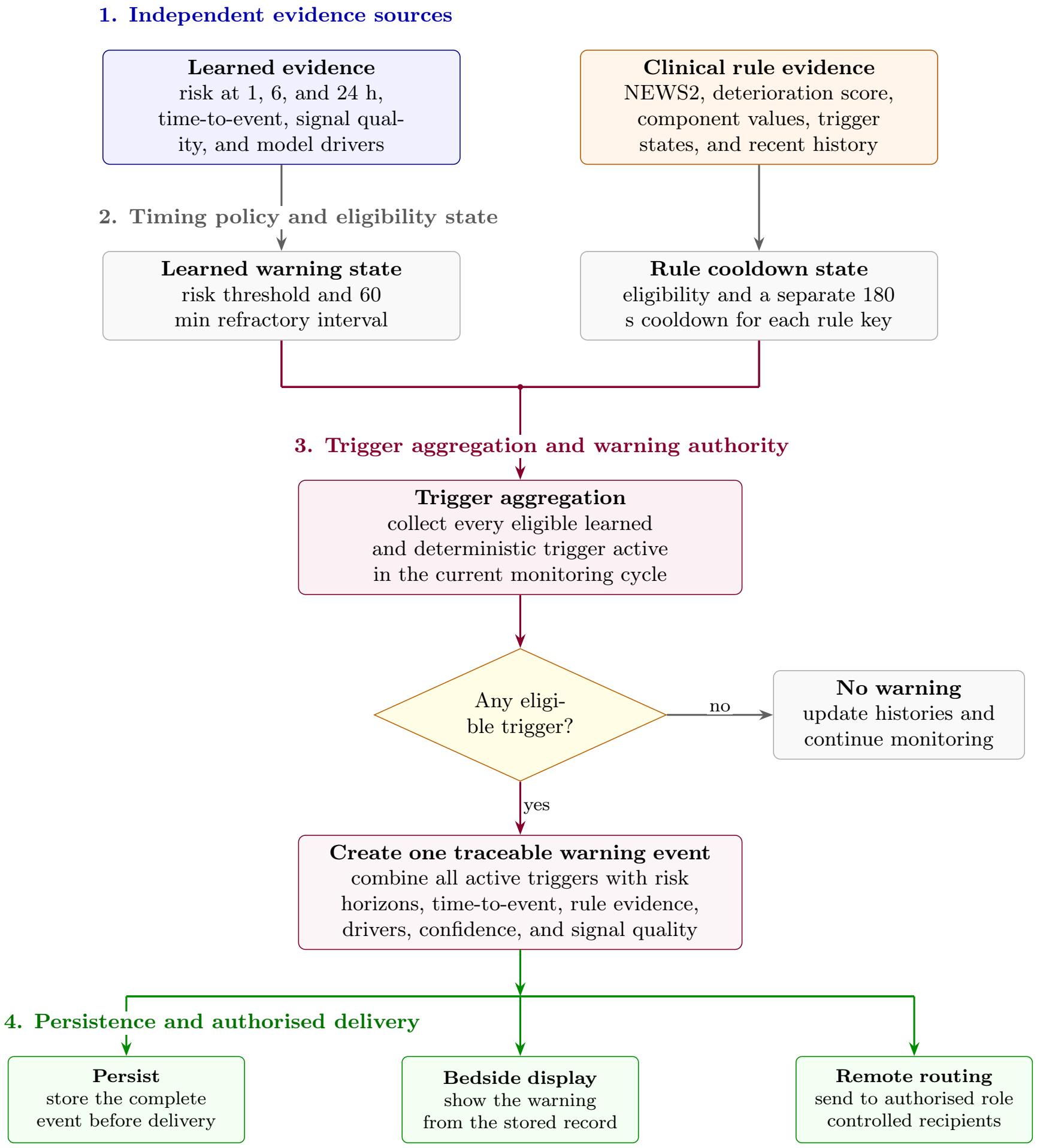

\subsection{Event logging and alert delivery}

Every warning is stored before it is delivered. The record contains the timestamp,
active triggers, 1, 6, and 24 hour risks, the time-to-event estimate, the
deterministic score, NEWS2, component values, leading drivers, signal quality,
and a descriptive confidence value. The leading drivers are the two rule
components with the largest weighted contributions and the risk head with the
largest value, identified deterministically from the stored values, so every
warning carries a machine-readable account of why it was raised. The confidence
value is a categorical label (high, medium, low) derived from data completeness
and branch agreement: high requires that all streams pass quality control and
that the learned and rule branches agree on the direction of deterioration;
medium denotes partial data or disagreement; low denotes missing streams or
discordant evidence. The time-to-event value is the normalised estimate of
Section~\ref{sec:temporal} expressed in hours, and is carried as auxiliary
context rather than a warning criterion.

The local interface reads the same record that is given to the remote alert
router. Remote recipients are selected by message category and role. This gives
bedside and remote users one consistent account of the event. The prototype uses
Telegram as the remote channel for demonstration purposes only: standard
Telegram cloud chats are not end-to-end encrypted, so any deployment must
authenticate recipients by role, minimise patient-identifying payloads, and log
delivery at the hospital boundary. Plain-language summaries are generated from
the stored evidence record by deterministic templating; no language model is
involved.

\begin{algorithm}[H]
\caption{Traceable warning storage and delivery}
\label{alg:routing}
\begin{algorithmic}[1]
\State \textbf{Input:} warning evidence record and registered recipient roles
\State insert the complete record into the clinical event table
\State update the bedside warning panel from the stored record
\State label the message category as Warnings
\For{each registered remote recipient}
    \If{the recipient role is authorised for Warnings}
        \State send a concise alert with trigger, current values, risk horizons, and time
        \State record delivery success or failure
    \EndIf
\EndFor
\If{an explanation is requested}
    \State generate a templated plain-language summary only from the stored evidence record
    \State do not change the warning state, score, thresholds, or recipients
\EndIf
\end{algorithmic}
\end{algorithm}

\subsection{Offline replay and evaluation of the learned branch}

Held out patient records are replayed in chronological order to reproduce the
operation of the learned pathway within a bedside monitor. An alert occurs when
the 6 hour risk reaches 0.5. After an alert, further learned alerts are suppressed
for 60 minutes. This replay does not claim to validate the full Hybrid AI decision
agent because the synthetic study does not reproduce all bedside rule inputs or
human response processes. Performance of the prediction branch is
measured by AUROC, area under the precision recall curve, and Brier score at each
horizon. Confidence intervals are calculated with 1000 patient-level bootstrap
samples. Additional measures include positive predictive value at fixed
sensitivity, sensitivity at a fixed alert budget, alerts per patient day, lead
time for true alerts, calibration, and time-averaged AUC across lead time intervals
of 0 to 1, 1 to 6, and 6 to 24 hours.

Robustness is examined on the synthetic replay by introducing ECG and PPG noise,
baseline wander, mains interference, partial flatline, saturation, noisy vital
signs, missing PPG, delayed feature vectors, and a simulated PPG failure during a
stay. Waveform perturbations are passed through the original encoders before risk
calculation. These tests assess numerical and operational stability under
controlled conditions and do not represent clinical robustness.

\begin{algorithm}[H]
\caption{Chronological alert replay}
\label{alg:sim}
\begin{algorithmic}[1]
\For{each window in chronological order for one patient}
    \State append standardised features and retain the most recent 72 windows
    \State calculate risk for the selected alert horizon
    \If{risk reaches the threshold and the refractory interval has elapsed}
        \State issue an alert and record its time and risk
    \EndIf
\EndFor
\end{algorithmic}
\end{algorithm}

\begin{algorithm}[H]
\caption{Patient level bootstrap procedure}
\label{alg:boot}
\begin{algorithmic}[1]
\For{$b = 1, \ldots, 1000$}
    \State sample patient/subject identifiers with replacement
    \State for each draw occurrence, append all eligible windows for that identifier
    \State retain the draw occurrence as a separate bootstrap copy
    \If{both outcome classes are represented}
        \State calculate the performance measure
    \Else
        \State count the draw as invalid for this measure
    \EndIf
\EndFor
\State define the confidence interval by the 2.5 and 97.5 percentiles
\State report the number of valid draws out of 1000
\end{algorithmic}
\end{algorithm}

\section{Technical feasibility demonstration}\label{sec:results}

The experiments in this section exercise the learned prediction pathway,
chronological alert replay, the rule-based evidence branch and its hybrid
aggregation with the learned pathway, and selected robustness mechanisms. They
do not measure prospective clinical benefit or the combined performance of the
full Hybrid AI architecture. The findings are therefore interpreted as
engineering and model behaviour rather than clinical evidence.

\subsection{Controlled synthetic demonstration}

The synthetic cohort contains 240 patients generated with seed 42, including 122
simulated arrest events, for a total of 175,525 five-minute windows. A generator
honesty check compared case and control distributions before the onset of the
deterioration drift: none of the eight heart rate, blood pressure, or oxygen
saturation tests reached significance after Bonferroni correction, confirming
that the drift term is the only systematic difference between cases and controls
in the synthetic construction. The cohort was split by patient into 153 training,
39 validation, and 48 held-out test patients (74, 19, and 29 events respectively),
with the most recently admitted patients forming the test set. Windows within
15 minutes of an arrest were excluded, and alert statistics were computed under
the within-horizon definition of a true alert.

Table~\ref{tab:baselines} compares conventional classifiers with FEAN on the
patient-level validation split. Logistic regression and gradient boosting perform
strongly because the deterioration process is deterministic by construction. FEAN
provides the temporal reference model for the remaining experiments. Training was
repeated with three seeds (42, 1, and 2); the 6 hour validation AUROC for FEAN
ranged from 0.937 to 0.949 across seeds. As a further reference, the modified
early warning score (MEWS) reached sensitivity 0.796 at 1 hour and 1.00 at 6 and
24 hours with positive predictive value 1.00 at both longer horizons; these
ceiling values are degenerate by construction, because the synthetic drift moves
the MEWS components monotonically and only before arrest.

\begin{table}[H]
\centering
\caption{AUROC and AUPRC on the patient-level synthetic validation split
(39 patients, 19 events). FEAN values are for seed 42; AUPRC is not exported
for the FEAN run.}
\label{tab:baselines}
\setlength{\tabcolsep}{4pt}
\resizebox{\textwidth}{!}{%
\begin{tabular}{lcccccc}
\toprule
Model & \multicolumn{2}{c}{1 h} & \multicolumn{2}{c}{6 h} & \multicolumn{2}{c}{24 h} \\
\cmidrule(lr){2-3}\cmidrule(lr){4-5}\cmidrule(lr){6-7}
 & AUROC & AUPRC & AUROC & AUPRC & AUROC & AUPRC \\
\midrule
Logistic regression & 1.000 & 0.997 & 0.961 & 0.949 & 0.752 & 0.793 \\
Gradient boosting & 1.000 & 0.999 & 0.994 & 0.992 & 0.794 & 0.823 \\
FEAN temporal model & 0.999 & --- & 0.949 & --- & 0.746 & --- \\
\bottomrule
\end{tabular}
}
\end{table}

\begin{figure}[H]
\centering
\includegraphics[width=0.78\linewidth]{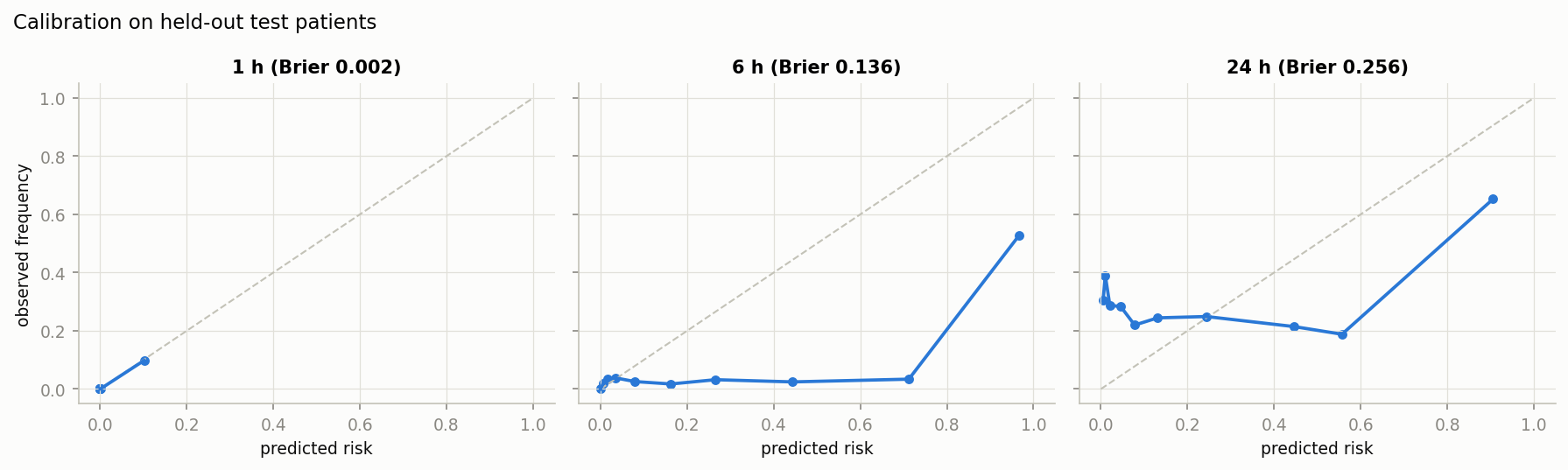}
\caption{Calibration output for each prediction horizon on the held-out synthetic
test set. Predicted risk is compared with observed frequency, and the diagonal
represents perfect calibration.}
\label{fig:calib}
\end{figure}

Table~\ref{tab:test} reports the held-out test evaluation on 48 unseen patients.
Intervals are patient-level bootstrap confidence intervals from 1000 resamples of
patient identities, which is the level at which the sampling uncertainty of this
demonstration is defined. The 1 hour horizon is near-perfect by construction: the
quadratic drift concentrates its final, strongest changes inside the last hour.
At 6 hours discrimination remains substantial, while the 24 hour interval covers
chance. The 6 hour Brier score of 0.136 is worse than a constant forecast at the
observed prevalence (0.069), so the 6 hour probabilities are informative for
ranking but poorly calibrated; the corresponding plot is shown in
Figure~\ref{fig:calib}.

\begin{table}[H]
\centering
\small
\caption{Held-out synthetic test evaluation (48 patients, 26,635 windows;
95\% confidence intervals use patient-level bootstrap resampling, with up to 1000
draws. The saved result table does not report the valid-draw count. Brier scores are compared
with a constant forecast at the observed prevalence.}
\label{tab:test}
\resizebox{\textwidth}{!}{%
\begin{tabular}{lccccc}
\toprule
Horizon & Positive windows & AUROC (95\% CI) & AUPRC & Brier score & Prevalence \\
\midrule
1 h & 261 & 0.998 (0.997, 1.000) & 0.943 & 0.002 (0.010) & 0.98\% \\
6 h & 2,001 & 0.861 (0.838, 0.884) & 0.734 & 0.136 (0.069) & 7.5\% \\
24 h & 8,078 & 0.534 (0.490, 0.580) & 0.462 & 0.256 (0.211) & 30.3\% \\
\bottomrule
\end{tabular}
}
\end{table}

Chronological alert replay was performed for every test patient under the 6 hour
policy. Table~\ref{tab:alerts} summarises the alert behaviour. All 29 test
patients with an arrest were alerted inside the horizon, with first true alert
lead times between 3.0 and 5.9 hours (median 4.5 hours). Controls also generated
alerts: the most active control produced 55 alerts over 24 hours (15.8 per patient
day), and alert rates among cases reached 17.9 per patient day. The positive
predictive value at a sensitivity of 0.8 is therefore high at 1 hour but low at
longer horizons, which reflects the alarm burden expected when a threshold
operates on a rare, slowly developing event.

\begin{table}[H]
\centering
\small
\caption{Alert behaviour for the 48 held-out synthetic test patients under the
6 hour alert policy (threshold 0.5, 60 minute refractory period, within-horizon
true alert definition).}
\label{tab:alerts}
\begin{tabular}{lc}
\toprule
Measure & Value \\
\midrule
Test patients with an arrest alerted within horizon & 29 of 29 \\
First true alert lead time, minimum, median, maximum & 3.0, 4.5, 5.9 h \\
Alerts per patient day among cases, range & 1.8 to 17.9 \\
False alerts per patient day among controls, range & 0.9 to 15.8 \\
PPV at sensitivity 0.8 for 1, 6, and 24 h & 0.977, 0.170, 0.294 \\
Sensitivity at 1 alert per day for 1, 6, and 24 h & 1.000, 1.000, 1.000 \\
Time averaged AUC across lead time intervals & 0.730 \\
\bottomrule
\end{tabular}
\end{table}

Feature ablation results are shown in Table~\ref{tab:ablation}. The vital signs
alone carry the strongest signal, and adding engineered features changes little,
because the generator places the case--control difference in the vital sign drift
by construction. The embedding block contributes the least and increases the
number of replay alerts; vital signs alone also produced more true alerts (159)
than the complete model (136). These comparisons describe the synthetic
construction and should not be interpreted as clinical estimates.

\begin{table}[H]
\centering
\small
\caption{Feature block ablations after 20 epochs, reported as synthetic
validation AUROC (seed 42) with held-out test alert counts under the 6 hour
policy.}
\label{tab:ablation}
\resizebox{\textwidth}{!}{%
\begin{tabular}{lcccc}
\toprule
Feature set & 1 h & 6 h & 24 h & Test alerts, true of total \\
\midrule
All features & 0.999 & 0.949 & 0.746 & 136 of 755 \\
Vital signs only & 1.000 & 0.989 & 0.837 & 159 of 344 \\
Vital signs and engineered features & 1.000 & 0.986 & 0.830 & 158 of 408 \\
Vital signs and embeddings & 1.000 & 0.947 & 0.748 & 136 of 787 \\
\bottomrule
\end{tabular}
}
\end{table}

A separate fusion comparison projects each modality before combination and applies
gated fusion, modality attention, or static weights with explicit presence masks.
The 6 hour validation AUROC was 0.932 for direct concatenation, 0.944 for gated
fusion, 0.968 for modality attention, and 0.941 for static weights. When PPG was
removed during evaluation, gated fusion and static weighting improved to 0.972 and
0.960, whereas modality attention declined to 0.942. The mask-aware variants thus
recovered the absent stream through their learned missing-signal representation,
while attention redistributed its weight across fewer modalities. These are
diagnostic observations on synthetic data rather than population estimates.

\begin{figure}[H]
\centering
\includegraphics[width=0.82\linewidth]{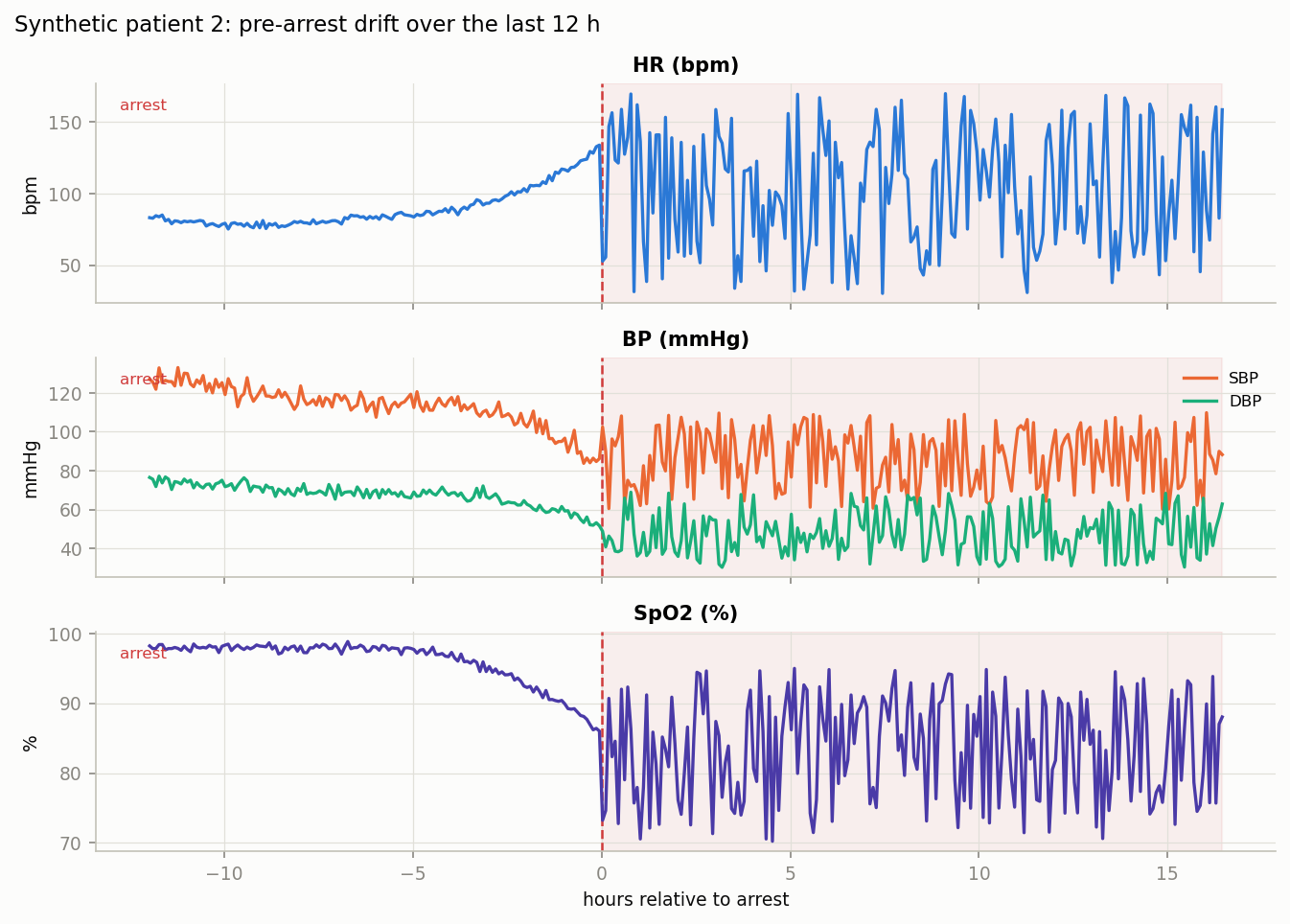}
\caption{Physiological drift during the final 12 hours before simulated arrest.
Heart rate, blood pressure, and oxygen saturation are shown. The shaded period
after arrest is excluded from downstream analysis.}
\label{fig:drift}
\end{figure}

\begin{figure}[H]
\centering
\includegraphics[width=0.82\linewidth]{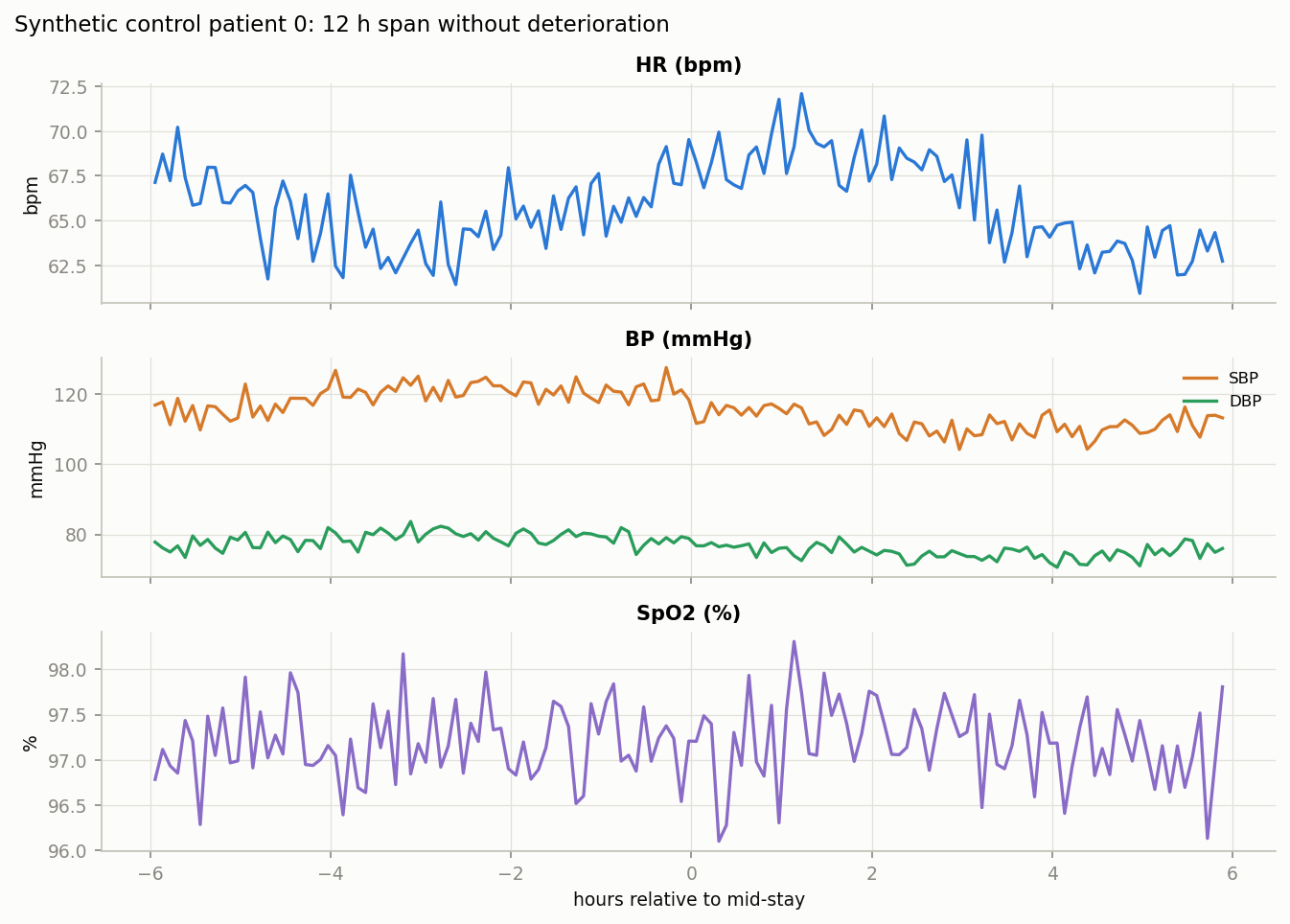}
\caption{Sanity trajectory for one synthetic case patient over the full stay:
the vital signs are stationary before the deterioration drift begins in the
final hours, and the post-arrest region is excluded from downstream analysis.}
\label{fig:sanity}
\end{figure}

\begin{figure}[H]
\centering
\includegraphics[width=0.82\linewidth]{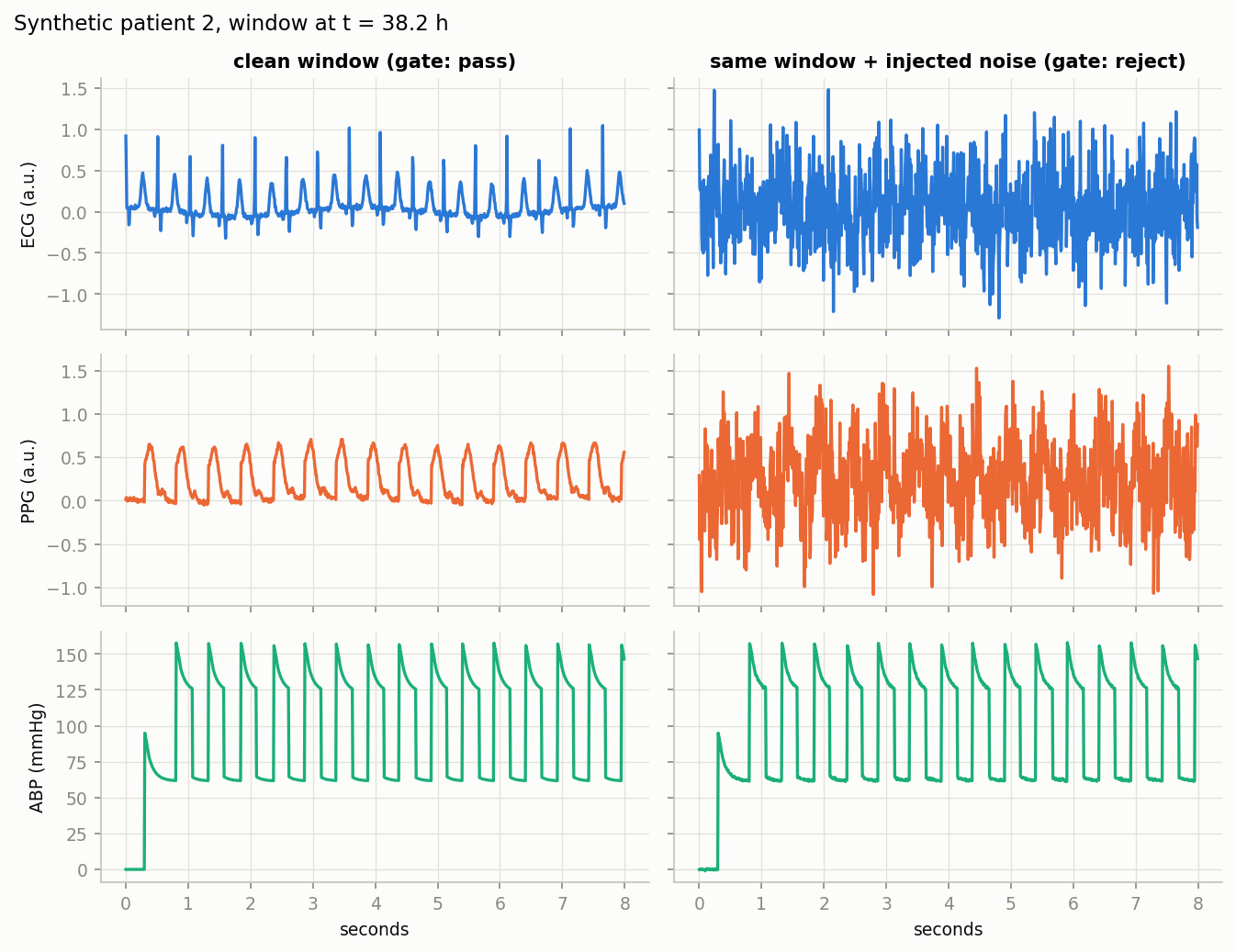}
\caption{A clean 30 second ECG, PPG, and arterial pressure window (left) and the
same window after a noise artefact is introduced (right). The quality gate rejects
the corrupted window.}
\label{fig:waves}
\end{figure}

\begin{figure}[H]
\centering
\includegraphics[width=0.96\linewidth]{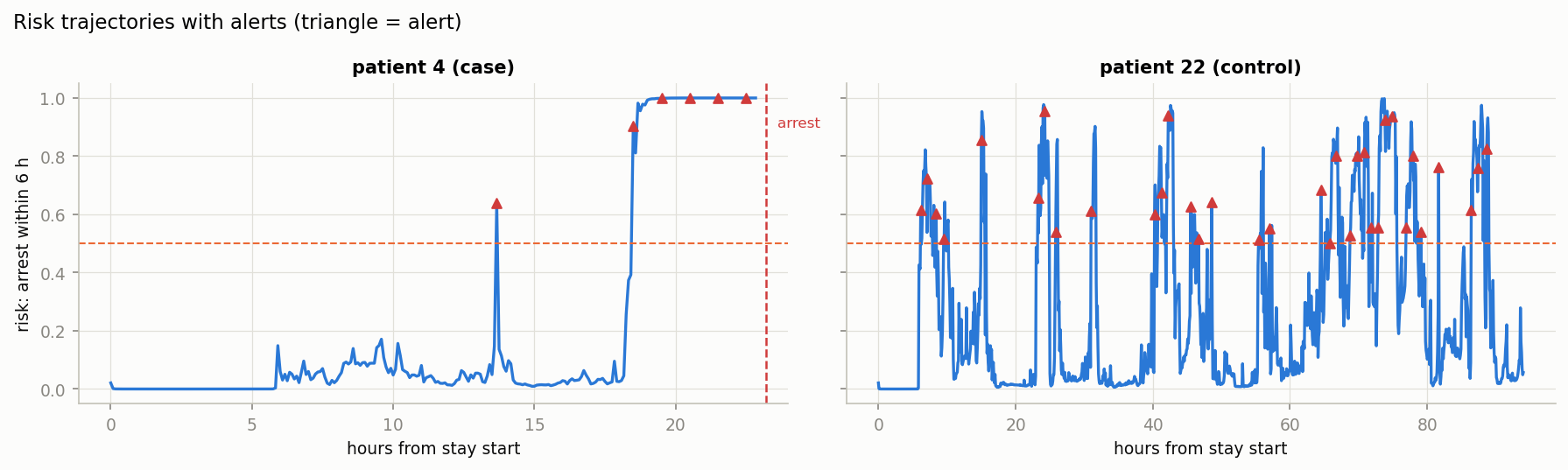}
\caption{Risk trajectories for selected held-out test patients. Triangles
identify alerts and the dashed line shows the alert threshold.}
\label{fig:traj}
\end{figure}

Figures~\ref{fig:drift} through \ref{fig:calib} show the simulated deterioration,
quality control example, held-out test risk trajectories, and calibration output.

\subsection{Rule branch and hybrid replay}\label{sec:hybridreplay}

The rule-based evidence branch (Section 3.9) was implemented and replayed over
the same 48 held-out test patients, together with the learned branch and the
hybrid decision agent (Section 3.10). The generator was extended with the three
manual observation channels the rules require---respiratory rate, temperature,
and the ACVPU consciousness level---plus a PPG-derived respiratory rate estimate
for the respiratory disagreement component. The new channels couple to the same
drift ramp as the original signals, and a generator honesty check confirmed that
none of the six new-channel tests detected a case/control difference outside the
drift window after Bonferroni correction.

Table~\ref{tab:hybrid} compares the three alerting configurations under the
6 hour policy. The rule branch fired 29 times across the test set, all 29 within
the 6 hour horizon of an arrest and none for controls, but its first true alert
came later than the learned branch (1.2 to 3.0 hours before arrest, against
3.0 to 5.9 hours) because the rule components only activate during the final
phase of the synthetic drift. The learned branch dominates the alarm burden of
the hybrid agent, contributing 755 of the 782 events, with alert rates up to
15.8 per patient day among controls. The hybrid agent added the rule events
without suppressing learned events, as specified by Algorithm 8, and its
positive predictive value improved from 0.18 to 0.21.

These numbers demonstrate the aggregation mechanics rather than clinical
performance. The rule components are defined on the very channels in which the
generator places the deterioration, so the near-perfect rule precision is a
property of the synthetic construction. The measured burden does, however,
quantify the open question raised in Section 3.10: in this replay the rules
contributed at most one event per case patient, and the burden was set almost
entirely by the learned branch.

\begin{table}[H]
\centering
\small
\caption{Hybrid replay on the 48 held-out synthetic test patients under the
6 hour policy: learned branch alone, rule branch alone, and the Algorithm 8
hybrid. Alert rates are medians with ranges across patients.}
\label{tab:hybrid}
\resizebox{\linewidth}{!}{%
\begin{tabular}{lcccccc}
\toprule
Configuration & Alerts & True alerts & Sensitivity & PPV & Alerts per patient day, case & Alerts per patient day, control \\
\midrule
Learned only & 755 & 136 & 1.00 & 0.18 & 8.5 (1.8 to 17.9) & 6.3 (0.9 to 15.8) \\
Rule only & 29 & 29 & 1.00 & 1.00 & 0.6 (0.4 to 1.9) & 0.0 \\
Hybrid & 782 & 163 & 1.00 & 0.21 & 9.2 (2.2 to 18.9) & 6.3 (0.9 to 15.8) \\
\bottomrule
\end{tabular}
}
\end{table}

\subsection{Real data transfer stress test}

The Sudden Cardiac Death Holter Database contains 23 records. We included the 20
records with a database-listed VF onset and excluded records 40, 42, and 49, for
which no VF onset is listed. Table~\ref{tab:sddbselection} gives the record-level
selection and annotation coverage. Event times were taken from the database's
listed VF-onset metadata and checked against each recording's duration; they were
not independently adjudicated from the ECG in this study. The database's record
number is also its subject identifier in the clinical-information listing, and
folds and bootstrap resamples use that identifier. The analysis contains 1798
five-minute windows from the 20 included subjects. Heart rate variability
features follow the ESC/NASPE 1996 standard and are computed over the full
five-minute window rather than a short segment. Evaluation used 5-fold
cross-validation grouped by subject ID. Sequence histories were constrained by
record and contiguous-span boundaries, random seeds were fixed, and confidence
intervals were generated with subject-level bootstrap sampling. Denominators: the 1 hour task compares
176 positive windows from all 20 records against 1622 negatives from 20
records; the 6 hour task compares 1107 positives from 20 records against 691
negatives from 13 records. The 24 hour horizon could not be evaluated because
only 17 negative windows exist before ventricular fibrillation onset.

\begin{table}[p]
\centering
\scriptsize
\caption{Record selection from the Sudden Cardiac Death Holter Database. Durations and VF onset times are those listed by PhysioNet. “Audited annotation” indicates that an audited beat-annotation file is supplied; it is distinct from the database-level VF-onset metadata used to define this study's endpoint. Records without a listed VF onset were excluded.}
\label{tab:sddbselection}
\resizebox{\textwidth}{!}{%
\begin{tabular}{ccccc}
\toprule
Record/subject ID & Duration & Listed VF onset & Audited beat annotation & Analysis \\
\midrule
30 & 13:42:16 & 13:42:16 & Yes & Included \\
31 & 13:58:40 & 13:42:24 & Yes & Included \\
32 & 12:37:06 & 12:36:52 & Yes & Included \\
33 & 12:32:48 & 12:32:14 & No & Included \\
34 & 12:58:37 & 12:56:08 & Yes & Included \\
35 & 13:12:10 & 13:11:44 & Yes & Included \\
36 & 13:09:16 & 13:07:56 & Yes & Included \\
37 & 14:36:51 & 14:36:30 & No & Included \\
38 & 11:04:49 & 10:58:24 & No & Included \\
39 & 16:14:58 & 14:59:42 & No & Included \\
40 & 16:18:51 & -- & No & Excluded: no listed VF onset \\
41 & 13:07:10 & 13:00:50 & Yes & Included \\
42 & 13:29:59 & -- & No & Excluded: no listed VF onset \\
43 & 16:27:34 & 16:26:59 & No & Included \\
44 & 16:48:06 & 16:34:58 & No & Included \\
45 & 12:46:29 & 12:42:24 & Yes & Included \\
46 & 12:36:24 & 12:36:18 & Yes & Included \\
47 & 12:18:23 & 11:16:38 & No & Included \\
48 & 11:24:55 & 11:24:32 & No & Included \\
49 & 14:43:35 & -- & Yes & Excluded: no listed VF onset \\
50 & 12:41:59 & 12:17:47 & No & Included \\
51 & 12:35:43 & 12:32:18 & Yes & Included \\
52 & 14:25:53 & 14:13:34 & Yes & Included \\
\bottomrule
\end{tabular}
}
\end{table}

Table~\ref{tab:sddb} reports the complete comparison. Direct transfer of the
model trained on synthetic data failed at both evaluated horizons. Models
trained on the Holter records produced a stronger 1 hour signal, particularly
when only engineered features were retained, but none provided reliable
discrimination at 6 hours. The conventional baselines fitted on the per-window
engineered features did not exceed chance at either horizon, confirming that
the 1 hour signal of the engineered-feature model comes from the temporal
aggregation of the FEAN architecture rather than the instantaneous window
statistics alone. The time-averaged AUROC across lead-time intervals of 0 to 1,
1 to 6, and 6 to 24 hours ranged from 0.452 to 0.469 across the six variants.

\begin{table}[H]
\centering
\scriptsize
\caption{Transfer stress test on 20 Holter records/subjects and 1798 windows with
five-minute (ESC/NASPE) heart rate variability features. Intervals are
descriptive subject-level bootstrap confidence intervals; valid-draw counts are
not reported in the saved result table. The 24 hour column rests on only
17 negative windows and is reported for completeness.}
\label{tab:sddb}
\resizebox{\linewidth}{!}{%
\begin{tabular}{lccccc}
\toprule
Model & 1 h AUROC & 1 h AUPRC & 6 h AUROC & 6 h AUPRC & 24 h AUROC \\
\midrule
Direct transfer of the synthetic model & 0.544 & 0.101 & 0.428 & 0.547 & 0.730 \\
FEAN with concatenation & 0.673 (0.557, 0.802) & 0.311 & 0.413 (0.345, 0.470) & 0.559 & 0.841 (0.760, 0.964) \\
FEAN with identity-adversarial training & 0.695 (0.602, 0.802) & 0.280 & 0.442 (0.376, 0.507) & 0.569 & 0.799 (0.745, 0.889) \\
FEAN with identity-adversarial training and PCGrad & 0.658 (0.552, 0.774) & 0.256 & 0.504 (0.443, 0.568) & 0.608 & 0.688 (0.566, 0.886) \\
FEAN with gated fusion and masks & 0.654 (0.533, 0.769) & 0.250 & 0.408 (0.365, 0.445) & 0.548 & 0.821 (0.757, 0.952) \\
FEAN with modality attention and masks & 0.594 (0.486, 0.709) & 0.253 & 0.486 (0.409, 0.549) & 0.605 & 0.801 (0.746, 0.897) \\
FEAN with static modality weights and masks & 0.655 (0.548, 0.767) & 0.253 & 0.407 (0.356, 0.454) & 0.549 & 0.811 (0.733, 0.945) \\
Engineered features only & 0.753 (0.690, 0.829) & --- & 0.535 (0.486, 0.591) & --- & 0.753 (0.673, 0.862) \\
Embeddings only & 0.710 (0.618, 0.813) & --- & 0.423 (0.376, 0.466) & --- & 0.808 (0.734, 0.947) \\
Logistic regression on engineered features & 0.574 (0.487, 0.652) & --- & 0.476 (0.394, 0.569) & --- & 0.592 (0.500, 0.686) \\
Gradient boosting on engineered features & 0.483 (0.426, 0.544) & --- & 0.362 (0.306, 0.423) & --- & 0.545 (0.464, 0.661) \\
Slow risk layer with 3 h blocks & 0.426 (0.193, 0.667) & --- & 0.313 (0.190, 0.400) & --- & --- \\
\bottomrule
\end{tabular}%
}
\end{table}

The result was not explained by a failure to optimise the networks. Training loss
decreased, while held-out loss remained flat or increased, and predictions covered
a broad range. Several folds became confidently inverted, indicating that patterns
learned from the 16 training patients did not transfer to the held-out records.

Identity probing was repeated under a held-out protocol: a linear probe fitted
on the training-fold window contexts of each fold and scored on the held-out
fold's windows, with chance defined as the majority-class share (0.356). No
variant identified a single held-out window correctly; accuracy was 0.000 for
every variant, below the majority-class chance. Patient-specific patterns
learned within the training distribution therefore do not transfer to unseen
patients, which bounds the interpretation of within-train probing (accuracies
of 0.13 to 0.47 on training-fold windows, chance 0.05): the model overfits
patient-specific detail rather than carrying a transferable patient signature.
That the embeddings retain such within-cohort attributes is consistent with
the finding of Abbaspourazad and colleagues that wearable PPG and ECG
foundation models encode participant demographic and health information
\cite{abbaspourazad2023}. Adversarial training slightly improved horizon
performance in the earlier analysis without removing within-train identity
information, which is expected when outcome and patient identity are
confounded within a cohort.

Concatenation, gated fusion, and static weighting produced similar results.
Presence masks kept predictions finite when streams were unavailable but did not
alter the ordering of the variants. The 1 hour discrimination was carried mainly
by engineered heart rate variability and ectopy features, while the ECG-FM
embedding reduced performance in the complete model. Attention analysis showed
that FEAN distributed salience across the available history and assigned almost no
weight to the current window.

\begin{figure}[H]
\centering
\includegraphics[width=0.94\linewidth]{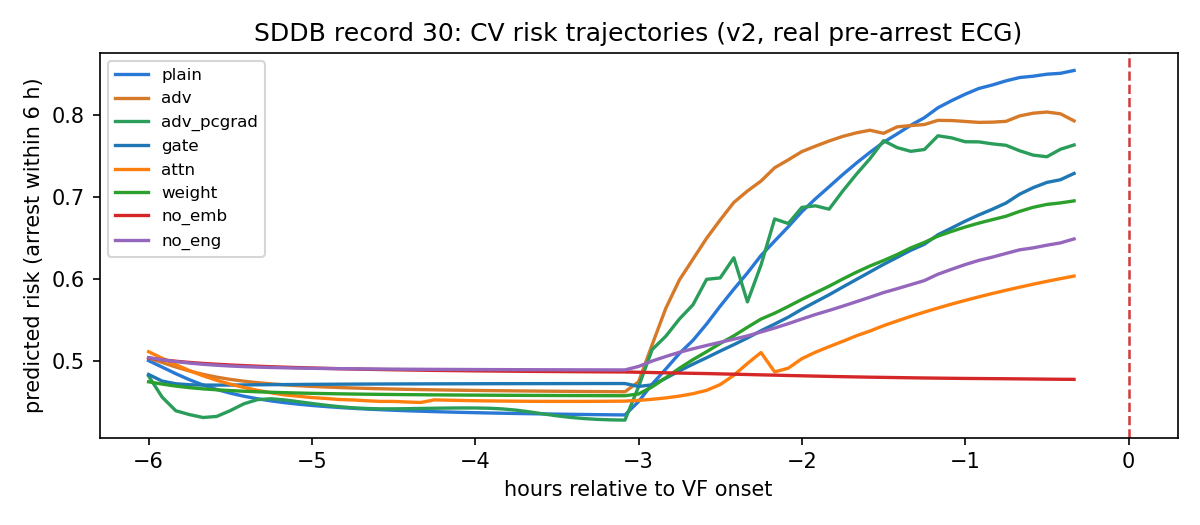}
\caption{Cross validated 6 hour risk trajectories for one Holter patient. The
variants rise as ventricular fibrillation approaches in this record, but this
pattern was not consistent across held-out patients and did not yield reliable
6 hour discrimination.}
\label{fig:sddb}
\end{figure}

\begin{figure}[H]
\centering
\includegraphics[width=0.78\linewidth]{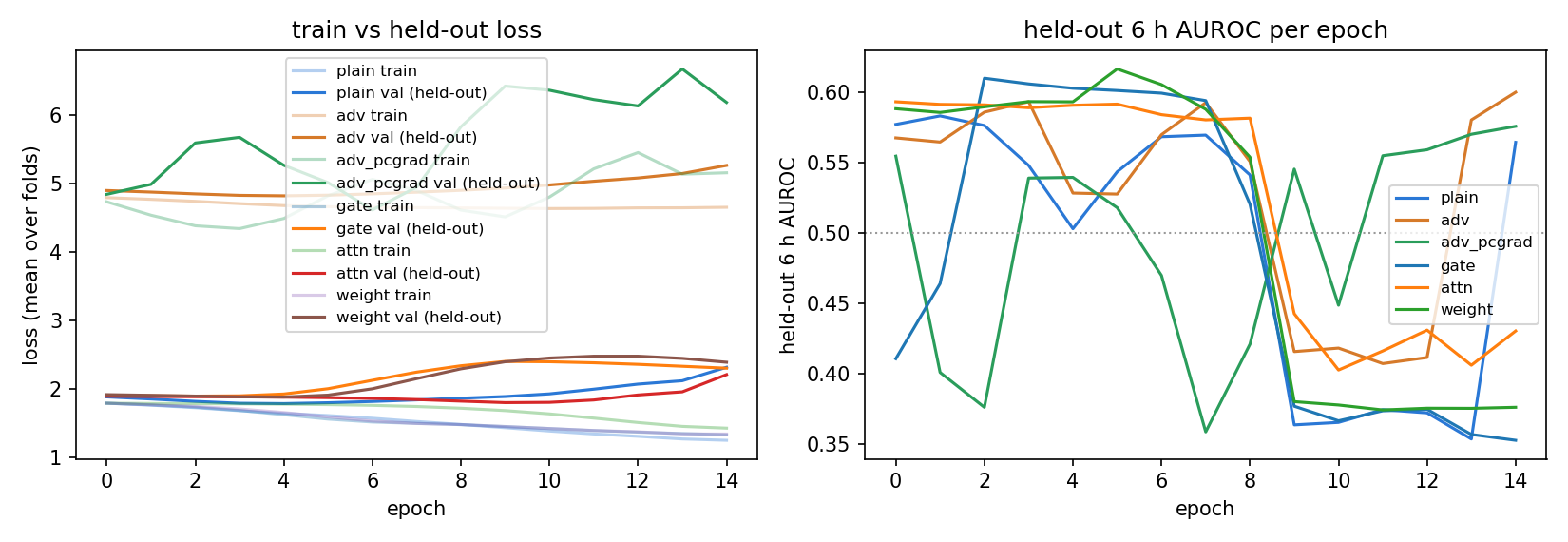}
\caption{Mean training and held-out loss across folds for the identity-adversarial
variants (left), with held-out 6 hour AUROC across training epochs (right). Training
improvement does not produce stable held-out discrimination.}
\label{fig:sddb_curves}
\end{figure}

\begin{figure}[H]
\centering
\setlength{\tabcolsep}{2pt}%
\begin{tabular}{ccc}
\includegraphics[width=0.30\linewidth]{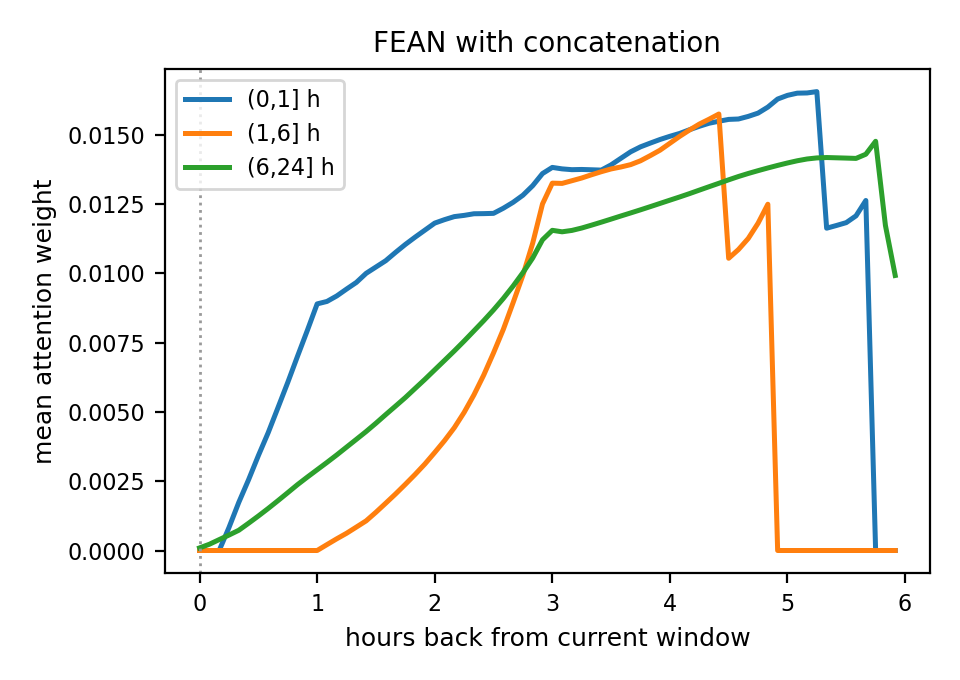} &
\includegraphics[width=0.30\linewidth]{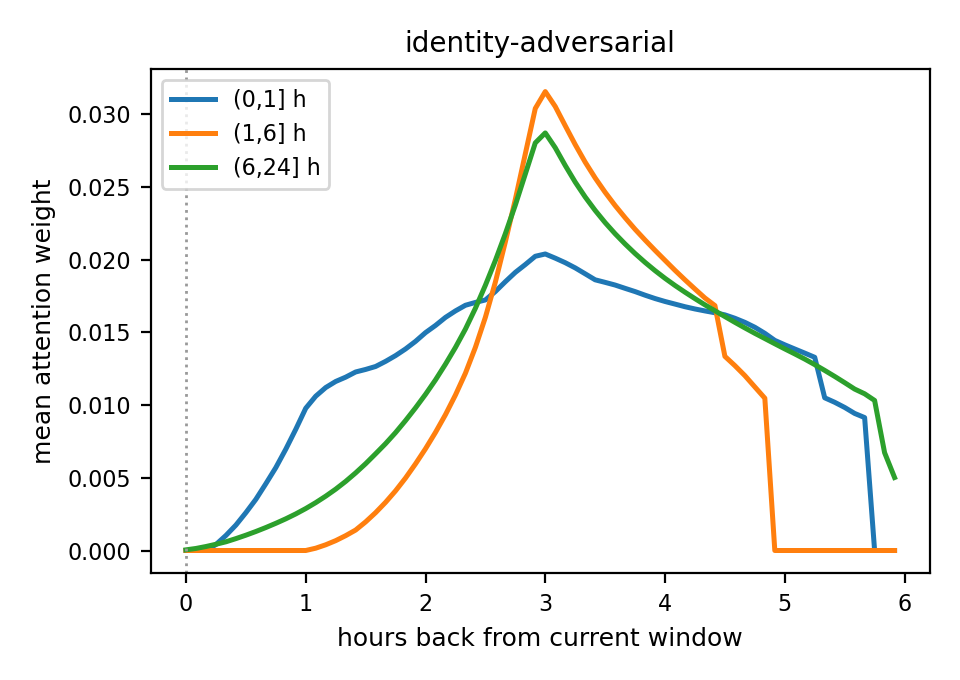} &
\includegraphics[width=0.30\linewidth]{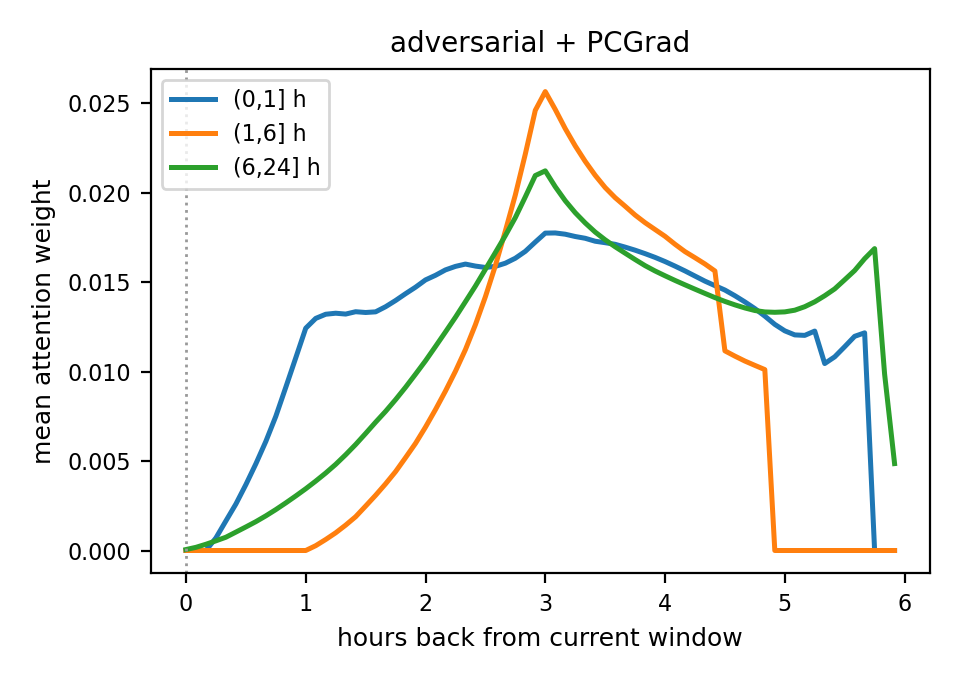} \\
\includegraphics[width=0.30\linewidth]{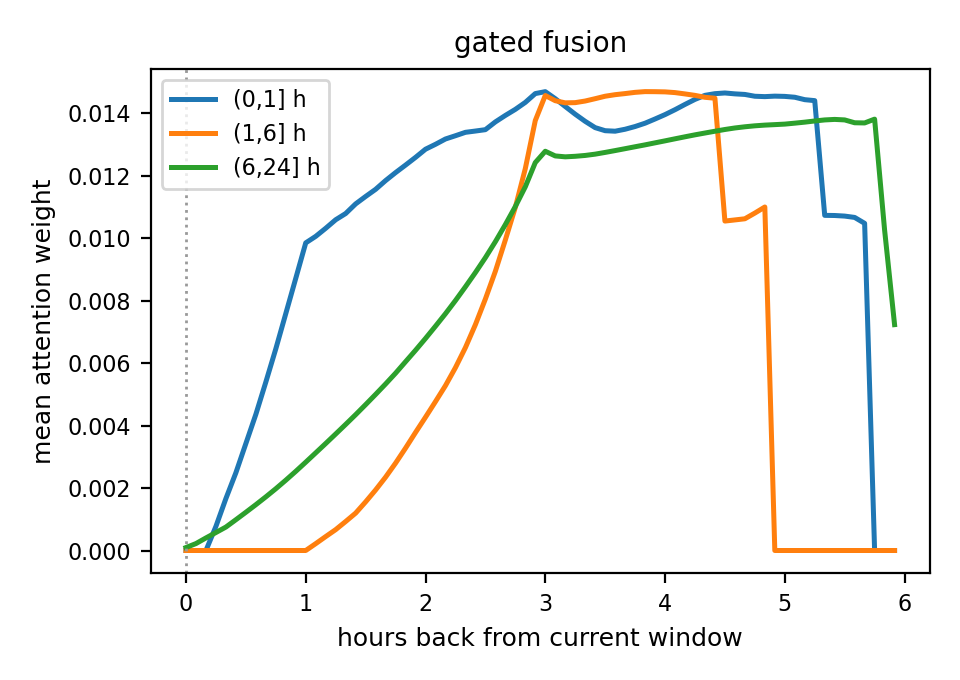} &
\includegraphics[width=0.30\linewidth]{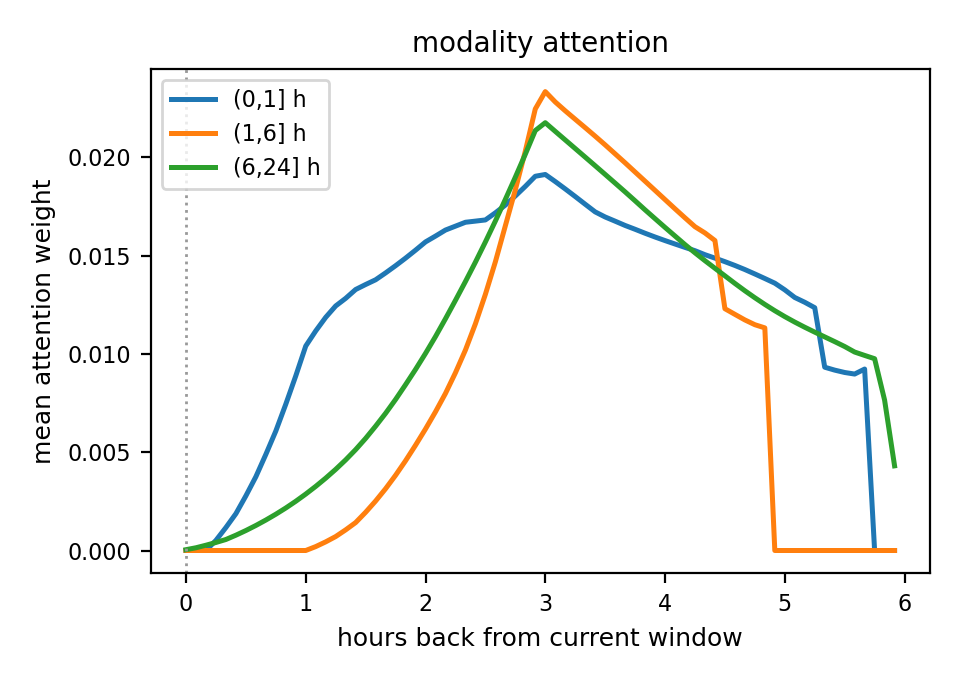} &
\includegraphics[width=0.30\linewidth]{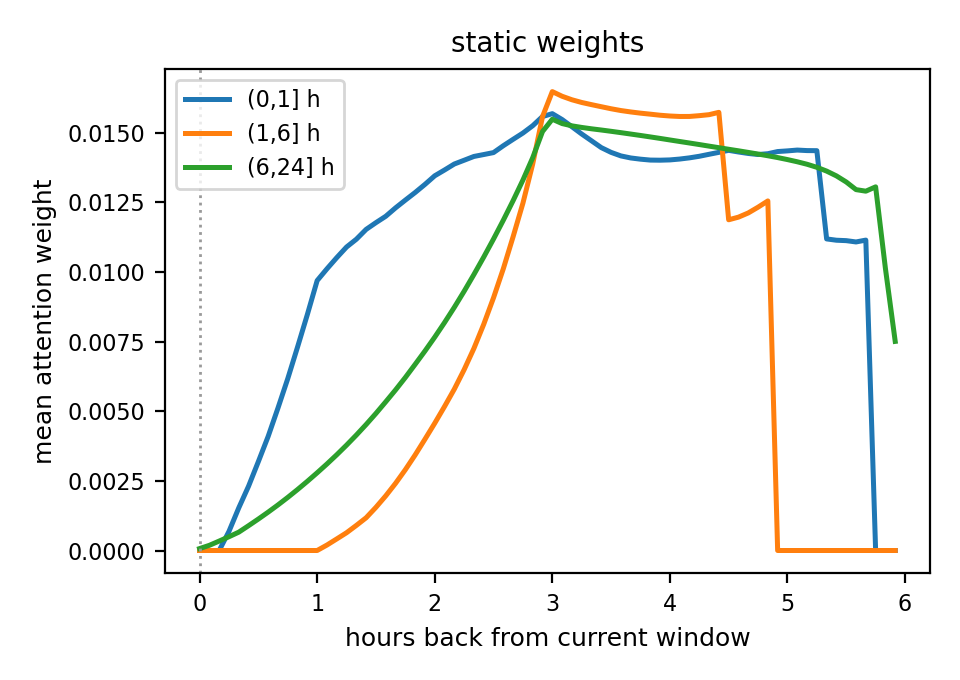} \\
\end{tabular}
\caption{Mean attention salience across folds by prediction horizon and distance
from the current window, one panel per variant. The models distribute attention
across the history and assign little weight to the current window.}
\label{fig:sddb_attention}
\end{figure}

\subsection{Slow risk layer}

The slow risk analysis aggregates QT interval, T wave alternans, QRS width, and
long term heart rate variability over 3 hour blocks. Logistic regression was
evaluated on 59 blocks from 16 records with grouped cross-validation and a
0.5 hour label margin. The 1 hour AUROC was 0.426 (0.193, 0.667) from five positive
blocks, while the 6 hour AUROC was 0.313 (0.190, 0.400) from 28 positive blocks.
These longer interval ECG markers did not separate blocks near arrest from more
distant blocks in this dataset.

\begin{figure}[H]
\centering
\includegraphics[width=0.94\linewidth]{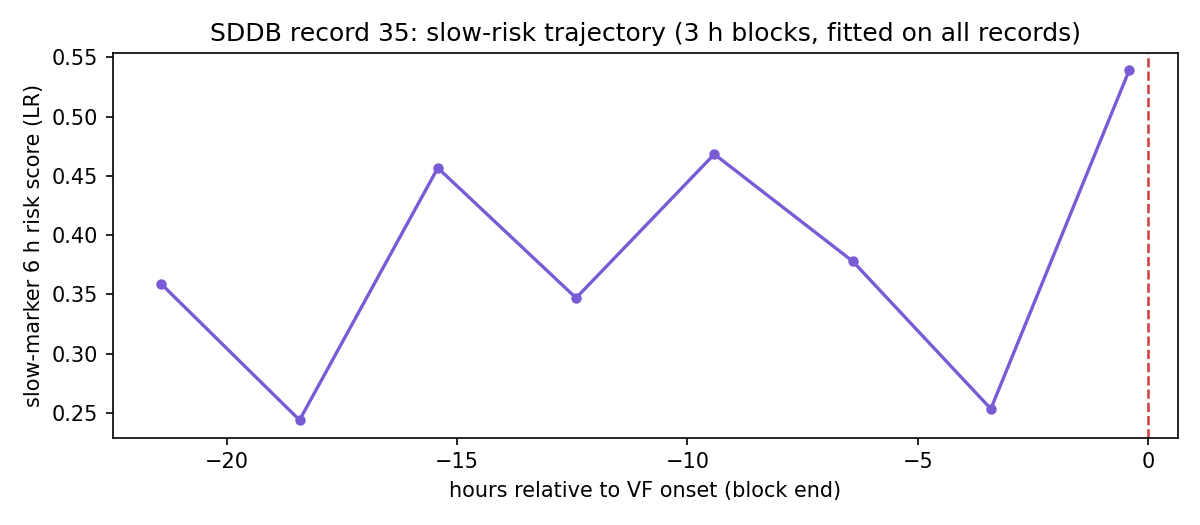}
\caption{Illustrative slow risk trajectory for the record with the longest
prearrest region. Logistic regression was fitted on all records for this
visualisation. The score does not rise consistently as the event approaches.}
\label{fig:slow_risk}
\end{figure}

\subsection{Controlled robustness analysis}

Robustness was evaluated on the 48 patient held-out synthetic test set with three
models trained on the synthetic cohort: direct concatenation with zero filling,
mask-aware gated fusion, and mask-aware static weighting. The metric was the
6 hour AUROC calculated from patient-level window sequences. Waveform corruption
was applied to the cached 30 second segments and passed through ECG-FM at 500 Hz
or PaPaGei-S at 125 Hz before window-level risk calculation. Feature perturbations
were applied directly to the fused window vectors.

The quality gates were deliberately bypassed for this analysis. Flatline and
saturation would normally be rejected before prediction, so passing these signals
through the encoders tests the stronger condition in which corruption reaches the
model. Table~\ref{tab:robustness} reports the 6 hour results. The clean condition
and the feature-level perturbations are evaluated on the full 48 patient test set
with patient-level bootstrap intervals; the waveform perturbations re-embed 200
windows through the encoders and are reported as point estimates because
re-embedding the full test set is prohibitively slow on CPU.

\begin{table}[H]
\centering
\scriptsize
\caption{Synthetic 6 hour AUROC under signal, timing, and missing modality
perturbations, evaluated on the 48 patient held-out test set. Feature-level
perturbations carry patient-level bootstrap 95\% confidence intervals; waveform
perturbations are point estimates on 200 re-embedded windows.}
\label{tab:robustness}
\resizebox{\textwidth}{!}{%
\begin{tabular}{lccc}
\toprule
Perturbation & Concatenation & Gated fusion & Static weights \\
\midrule
Clean & 0.853 (0.825, 0.878) & 0.907 (0.889, 0.929) & 0.883 (0.863, 0.904) \\
\midrule
Missing PPG & 0.866 (0.838, 0.895) & 0.874 (0.851, 0.902) & 0.869 (0.851, 0.888) \\
PPG failure during stay & 0.878 (0.855, 0.902) & 0.942 (0.923, 0.963) & 0.930 (0.913, 0.946) \\
Delay of 5 min & 0.846 (0.817, 0.872) & 0.900 (0.881, 0.923) & 0.876 (0.856, 0.898) \\
Delay of 10 min & 0.840 (0.809, 0.866) & 0.894 (0.874, 0.916) & 0.869 (0.848, 0.892) \\
Delay of 15 min & 0.833 (0.802, 0.861) & 0.887 (0.867, 0.910) & 0.863 (0.841, 0.886) \\
Vital sign noise at 0.5 standard deviations & 0.849 (0.821, 0.875) & 0.901 (0.881, 0.924) & 0.882 (0.863, 0.903) \\
Vital sign noise at 1.0 standard deviations & 0.846 (0.817, 0.872) & 0.868 (0.844, 0.893) & 0.875 (0.854, 0.897) \\
Vital sign noise at 2.0 standard deviations & 0.844 (0.814, 0.871) & 0.873 (0.850, 0.900) & 0.871 (0.846, 0.898) \\
ECG noise at 20 dB & 0.853 & 0.907 & 0.883 \\
ECG noise at 10 dB & 0.854 & 0.907 & 0.882 \\
ECG noise at 5 dB & 0.854 & 0.908 & 0.882 \\
ECG baseline wander & 0.852 & 0.907 & 0.883 \\
ECG interference at 50 Hz & 0.853 & 0.907 & 0.883 \\
Partial ECG flatline & 0.852 & 0.907 & 0.882 \\
ECG saturation & 0.854 & 0.907 & 0.882 \\
PPG noise at 5 dB & 0.853 & 0.907 & 0.884 \\
\bottomrule
\end{tabular}
}
\end{table}

Every perturbation family remained within 0.03 of its clean reference value at
6 hours. Clean-condition discrimination at the other horizons was 0.999, 1.000,
and 0.998 at 1 hour and 0.521, 0.614, and 0.596 at 24 hours for the
concatenation, gated, and weighted variants respectively; the perturbation
families were evaluated at 6 hours, where the alert policy operates. The delay
series produced the only consistent directional response:
concatenation declined from 0.853 to 0.833 as staleness increased to 15 minutes,
with the two mask-aware models showing similarly small reductions. The mid-stay
PPG failure scenario instead raised the gated and weighted scores (0.907 to 0.942
and 0.883 to 0.930), consistent with the learned missing-signal representation
outperforming the noisy synthetic PPG stream for these variants; concatenation,
which zero-fills the missing stream, moved least (0.853 to 0.878).

White ECG noise down to 5 dB and PPG noise at 5 dB did not reduce the score.
Vital sign noise up to twice the per feature standard deviation also produced
little change, which is consistent with temporal aggregation across 6 hours.
Removing PPG from the start of replay or during a stay had no material effect.
Baseline wander, 50 Hz interference, partial flatline, and saturation also
remained close to the clean result even though the quality gate was bypassed. This
finding measures stability of the encoders and downstream model under controlled
corruption; it does not show that such artefacts are harmless in clinical data.
Input delay was the only perturbation with a monotonic effect, although the change
remained small at 15 minutes.

\begin{figure}[H]
\centering
\includegraphics[width=0.72\linewidth]{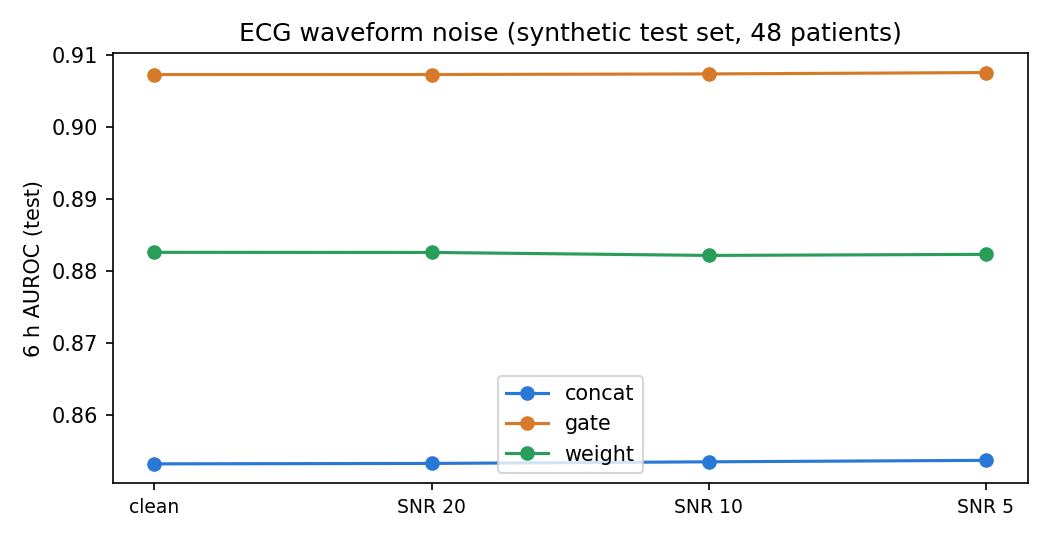}
\caption{Six hour AUROC for the three fusion variants across the waveform and
vital-sign noise families on the 48 patient held-out test set. Noise increases
from the clean condition to an SNR of 5 dB for ECG, and vital-sign noise reaches
twice the per-feature standard deviation; no degradation is observed.}
\label{fig:robustness_noise}
\end{figure}

\begin{figure}[H]
\centering
\includegraphics[width=0.66\linewidth]{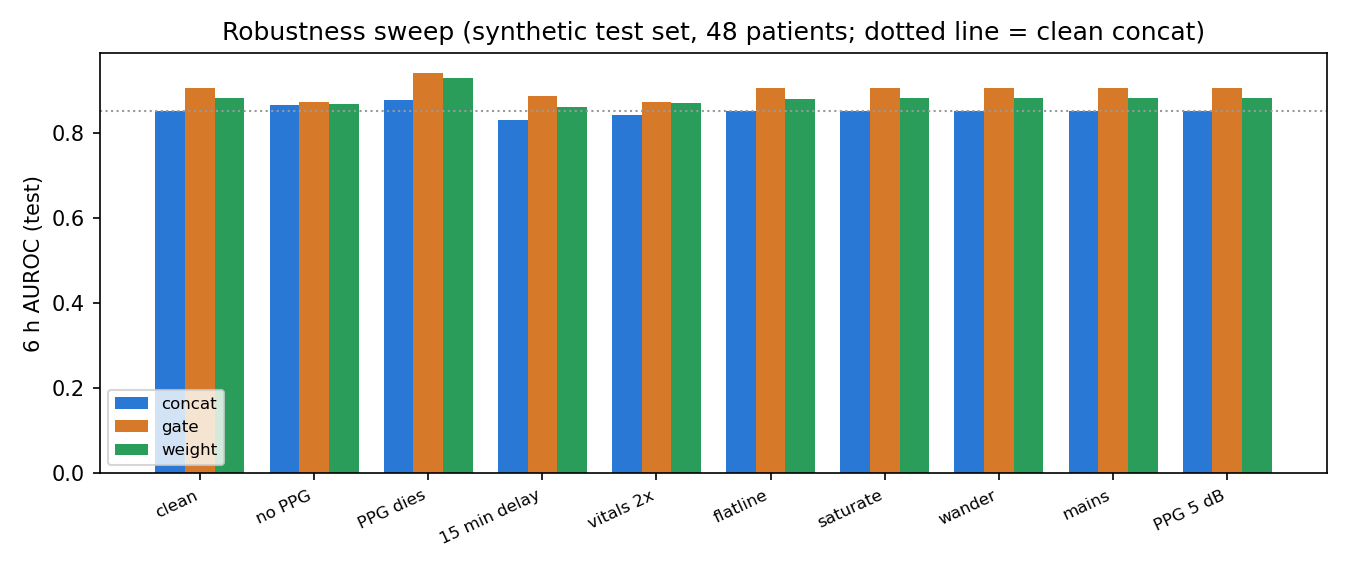}
\caption{Six hour AUROC for the three fusion variants across missing PPG,
mid-stay PPG failure, delayed inputs, ECG artefacts, and PPG noise on the
48 patient held-out test set. The dotted line shows the clean concatenation
result.}
\label{fig:robustness_sweep}
\end{figure}

These results have important limitations. The simulated risk signal is concentrated
in the vital sign and engineered feature blocks, so apparent waveform robustness
partly reflects the limited contribution of embeddings in this cohort. The tests do
not evaluate the quality gates themselves, and the waveform perturbations are point
estimates from 200 re-embedded windows rather than the full test set. Real data
robustness of the embedding pathway remains unresolved because the Holter dataset
lacks PPG and no evaluated variant provides dependable 6 hour discrimination. The
analysis is therefore an engineering stress test, not evidence of clinical
robustness.
\subsection{Summary of technical findings}

The controlled synthetic experiments demonstrate that the pipeline can execute
feature extraction, temporal prediction, alert replay, alternative fusion,
perturbation testing, and the hybrid aggregation of learned and rule-based
evidence. The hybrid replay quantified the alarm burden of the full architecture
on the synthetic cohort: the learned branch dominated the event count, while the
deterministic rules contributed precise but late alerts. Direct transfer to real
ECG recordings failed. Within the small Holter cohort, a limited 1 hour signal
was associated with engineered rate features rather than foundation model
embeddings, and no model showed dependable 6 hour discrimination. Identity
probing also showed that ECG embeddings retained patient-specific information.
These results define the present technical limits and support evaluation on
larger multimodal intensive care datasets.

\FloatBarrier
\section{Discussion}

\subsection{Architectural contribution}

The main contribution of this work is the separation of prediction, clinical
rules, decision authority, and communication. The learned branch can identify
patterns across long multimodal histories, while the deterministic branch exposes
the current NEWS2 state and recent physiological changes. The decision agent keeps
these sources independent until the final warning step. This makes disagreement
visible, preserves the reason for each warning, and prevents a conversational
model or message delivery service from changing a clinical threshold.

The architecture also addresses repeated alerting. Learned risk is controlled by
a 60 minute refractory interval, while each deterministic trigger has its own 180
second cooldown. When several triggers become active in one cycle, the system
creates one event containing all reasons rather than several competing messages.
This design should reduce duplicate warnings, although its effect on alarm burden
has not yet been evaluated prospectively.

\subsection{Scope, intended use, and limitations}

The proposed architecture is intended for research, offline replay, and controlled
technical assessment. It has not undergone a clinical trial, and the combined
prediction, decision, logging, and communication pathway has not been evaluated in
patient care. The present experiments therefore examine implementation feasibility
and selected model behaviour. They do not establish clinical safety, effectiveness,
or readiness for deployment.

The present 1297-input implementation is a technical prototype and does not include
demographic or body composition variables. Clinical model development will require
a large and diverse multicentre cohort with long, synchronised ECG and PPG
recordings, together with arterial pressure and routine vital signs when available.
Each patient record should also include age, sex, body mass index, height, weight,
baseline blood pressure, oxygen saturation, respiratory rate, and relevant health
conditions. These variables are needed to assess subgroup performance, calibration,
missing data effects, and generalisation across different patient populations. Any
use of patient context as a model input must preserve patient-level separation and
must be checked carefully for identity leakage.

Several reproducibility and system-evaluation items remain outside the present
experiments. The manuscript reports the cohort ranges, seeds, epoch count, batch
size, encoder identifiers, and broad signal-processing steps, but the exact
baseline-variable distributions, numerical quality-gate constants, deterministic
30-second segment offset, optimiser and learning rate, hidden dimensions, loss
weights, and parameter count must be supplied with the executed code/configuration
before the pipeline can be independently reproduced. The current baseline suite
does not include a logistic model on pooled six-hour feature summaries, so it does
not isolate the contribution of learned sequence modelling from simple temporal
aggregation. The robustness tests bypass the quality gates; quality-gate rejection
and recovery, frozen stale inputs, restart recovery, and alert-delivery failure and
retry have not been tested. These are open engineering checks, not demonstrated
capabilities.

The real data analysis identifies four limitations to transfer. First, the
20 eligible records/subjects are divided into five folds, leaving only 16
subjects for training in each fold, which is insufficient for robust
generalisation by the temporal network. Second, photoplethysmography, arterial
pressure, and vital sign inputs are absent from the Holter records and must be
filled with zeros, removing the modalities that carry the strongest haemodynamic
information. Third, identity probes show that the ECG embedding block retains
patient-specific information, and adversarial training did not remove this signal.
Fourth, these Holter recordings from the 1980s differ from
contemporary intensive care monitoring, and ventricular fibrillation may occur
without a gradual electrocardiographic prodrome several hours in advance.

The Sudden Cardiac Death Holter Database therefore cannot provide a complete test
of a multimodal haemodynamic early warning system. Instead, it evaluates an
electrocardiogram only setting. Engineered rate and ectopy features provide a
limited 1 hour signal, but no evaluated model gives dependable 6 hour
discrimination. The synthetic robustness results also cannot resolve this issue,
because synthetic risk is carried mainly by the vital sign and engineered feature
blocks rather than the waveform embeddings.

The next evaluation is planned for the credentialed MIMIC-III waveform database
\cite{johnson2016}. The Ext-CA annotation set \cite{hupextca2026} includes 36
arrest episodes from 31
intensive care patients
with photoplethysmography together with electrocardiography or arterial pressure.
In combination with the waveform matched subset, these data provide the modalities
for which the pipeline was designed. This analysis remains pending access approval
and will use the same patient-level evaluation and confidence interval procedures.

\paragraph{Clinical trial requirement.}
Clinical assessment should proceed in stages. A prospective observational study
should first deploy the architecture silently across multiple hospitals, without
showing warnings to clinical staff, while collecting synchronised ECG, PPG,
arterial pressure, vital signs, and patient context. This stage should test the
deterministic thresholds and patient factors and should measure data completeness,
calibration, subgroup performance, event sensitivity, positive predictive value,
warning lead time, false alerts, and delivery reliability. If predefined safety
and performance requirements are met, a controlled prospective clinical trial
should compare architecture supported monitoring with standard care under ethics
approval, clinician oversight, and independent safety monitoring. Until these
stages are completed, the agent layer should be regarded as a transparent research
framework rather than a clinical decision device.

\section{Conclusion}

We propose a Hybrid AI architecture for cardiac arrest early warning. The
architecture joins a multimodal temporal model with transparent clinical rules,
gives a single decision agent authority over warnings, stores the evidence for
every event, and uses separate agents for local and remote delivery. The controlled
synthetic demonstration exercised the predictive pathway, while the Holter stress
test exposed failure of direct transfer and the absence of reliable 6 hour
discrimination in an electrocardiogram only setting. A limited 1 hour signal was
associated with engineered features, while identity probing showed that learned
embeddings retained patient-specific information. These findings define the
architecture and its present limits rather than establish a clinical performance
claim. Evaluation with complete intensive care waveforms, testing of the integrated
agent pathway, and prospective clinical studies remain necessary before clinical
use.

\section*{Author Contributions}
\noindent
\begin{tabular}{@{}p{0.67\textwidth}p{0.28\textwidth}@{}}
\toprule
\textbf{Contribution} & \textbf{Author(s)}\\
\midrule
Conceptualisation, software, investigation, and writing---original draft & A.S.\\
Supervision, writing---review and editing & Q.U.A.M. and K.P.\\
\bottomrule
\end{tabular}
\par\smallskip
All authors have read and agreed to the manuscript.

\section*{Funding}
This research received no external funding.

\section*{Ethics Statement}
Not applicable: this study uses a synthetic cohort and an open, de-identified public dataset only. Informed consent was not applicable.

\section*{Data Availability}
The synthetic cohort generator, evaluation code, and result tables are available in the public GitHub repository at \url{https://github.com/Abrar051/Hybrid_AI_Architecture_Predicting_Cardiac_Arrest}. The Sudden Cardiac Death Holter Database is available through PhysioNet \cite{goldberger2000}. MIMIC-III and the Ext-CA annotation set require credentialed PhysioNet access \cite{johnson2016,hupextca2026}.

\section*{Conflicts of Interest}
The authors declare no conflicts of interest.

\section*{Abbreviations}
ABP, arterial blood pressure; AUPRC, area under the precision-recall curve; AUROC, area under the receiver operating characteristic curve; BiLSTM, bidirectional long short-term memory; ECG, electrocardiography; FEAN, feature extraction and aggregation network; HRV, heart rate variability; LSTM, long short-term memory; NEWS2, National Early Warning Score 2; PCGrad, projected conflicting gradients; PPG, photoplethysmography; PTT, pulse transit time; QC, quality control; RMSSD, root mean square of successive RR interval differences; SDNN, standard deviation of RR intervals; TTE, time-to-event; VF, ventricular fibrillation.


\begin{thebibliography}{99}
\small

\bibitem{acharya2015index}
Acharya UR, Fujita H, Sudarshan VK, Sree VS, Eugene LWJ, Ghista DN, Tan RS.
An integrated index for detection of sudden cardiac death using discrete wavelet
transform and nonlinear features. \textit{Knowledge Based Systems}.
2015;83:149--158.

\bibitem{acharya2015complexity}
Acharya UR, Fujita H, Sudarshan VK, Ghista DN, Lim WJE, Koh JE.
Automated prediction of sudden cardiac death risk using Kolmogorov complexity and
recurrence quantification analysis features extracted from HRV signals. In:
\textit{Proceedings of the IEEE International Conference on Systems, Man, and
Cybernetics}. 2015:1110--1115.

\bibitem{ebrahimzadeh2014}
Ebrahimzadeh E, Pooyan M, Bijar A. A novel approach to predict sudden cardiac
death using nonlinear and time frequency analyses from HRV signals.
\textit{PLoS One}. 2014;9:e81896. doi:10.1371/journal.pone.0081896.

\bibitem{ebrahimzadeh2019}
Ebrahimzadeh E, Foroutan A, Shams M, Baradaran R, Rajabion L, Joulani M, Fayaz F.
An optimal strategy for prediction of sudden cardiac death through a pioneering
feature selection approach from HRV signal. \textit{Computer Methods and Programs
in Biomedicine}. 2019;169:19--36.

\bibitem{murugappan2020}
Murugappan M, Murugesan L, Jerritta S, Adeli H. Sudden cardiac arrest prediction
using ECG morphological features. \textit{Arabian Journal for Science and
Engineering}. 2021;46:947--961.

\bibitem{murugappan2015}
Murugappan M, Murukesan L, Omar I, Khatun S, Murugappan S. Time domain features
based sudden cardiac arrest prediction using machine learning algorithms.
\textit{Journal of Medical Imaging and Health Informatics}. 2015;5:1267--1271.
doi:10.1166/JMIHI.2015.1525.

\bibitem{murukesan2014}
Murukesan L, Murugappan M, Iqbal M, Saravanan K. Machine learning approach for
sudden cardiac arrest prediction based on optimal heart rate variability features.
\textit{Journal of Medical Imaging and Health Informatics}. 2014;4:521--532.

\bibitem{amezquita2018}
Amezquita Sanchez JP, Valtierra Rodriguez M, Adeli H, Perez Ramirez CA. A novel
wavelet transform homogeneity model for sudden cardiac death prediction using ECG
signals. \textit{Journal of Medical Systems}. 2018;42:176.
doi:10.1007/s10916-018-1031-5.

\bibitem{shi2020}
Shi M, He H, Geng W, Wu R, Zhan C, Jin Y, Zhu F, Ren S, Shen B. Early detection of
sudden cardiac death by using ensemble empirical mode decomposition based entropy
and classical linear features from heart rate variability signals.
\textit{Frontiers in Physiology}. 2020;11:118.

\bibitem{yang2023}
Yang J, Sun Z, Zhu W, Xiong P, Du H, Liu X. Intelligent prediction of sudden
cardiac death based on multi domain feature fusion of heart rate variability
signals. \textit{EURASIP Journal on Advances in Signal Processing}. 2023;2023:26.
doi:10.1186/s13634-023-00992-6.

\bibitem{martinez2020}
Martinez-Alanis M, Bojorges Valdez E, Wessel N, Lerma C. Prediction of sudden
cardiac death risk with a support vector machine based on heart rate variability
and heartprint indices. \textit{Sensors}. 2020;20:5483.

\bibitem{panjaitan2023}
Panjaitan F, Nurmaini S, Partan RU. Accurate prediction of sudden cardiac death
based on heart rate variability analysis using convolutional neural network.
\textit{Medicina}. 2023;59:1394. doi:10.3390/medicina59081394.

\bibitem{holmstrom2023}
Holmström L, Zhang FZ, Ouyang D, Dey D, Slomka PJ, Chugh SS. Artificial
intelligence in ventricular arrhythmias and sudden death.
\textit{Arrhythmia and Electrophysiology Review}. 2023;12:e05.
doi:10.15420/aer.2022.42.

\bibitem{holmstrom2024}
Holmström L, Chugh H, Nakamura K, Bhanji Z, Seifer M, Uy Evanado A, et al. An ECG
based artificial intelligence model for assessment of sudden cardiac death risk.
\textit{Communications Medicine}. 2024;4:17.
doi:10.1038/s43856-024-00451-9.

\bibitem{obermeyer2026}
Obermeyer Z, Schubert A, Ross J, Mullainathan S, Lingman M. An ECG biomarker for
sudden cardiac death discovered with deep learning. \textit{Nature}.
2026;655:210--218. doi:10.1038/s41586-026-10674-6.

\bibitem{lu2025}
Lu SC, Chen GY, Liu AS, Sun JT, Gao JW, Huang CH, et al. Deep learning based
electrocardiogram model to predict emergency department cardiac arrest:
development and external validation study. \textit{Journal of Medical Internet
Research}. 2025;27:e67576.

\bibitem{kwon2018}
Kwon JM, Lee Y, Lee Y, Lee S, Park J. An algorithm based on deep learning for
predicting in-hospital cardiac arrest. \textit{Journal of the American Heart
Association}. 2018;7:e008678. doi:10.1161/JAHA.118.008678.

\bibitem{lee2021}
Lee YJ, Cho KJ, Kwon O, Park H, Lee Y, Kwon JM, et al. A multicentre validation
study of the deep learning based early warning score for predicting in-hospital
cardiac arrest in patients admitted to general wards. \textit{Resuscitation}.
2021;163:78--85. doi:10.1016/j.resuscitation.2021.04.013.

\bibitem{cho2023}
Cho KJ, Kim JS, Lee DH, Lee S, Song MJ, Lim SY, et al. Prospective, multicenter
validation of the deep learning based cardiac arrest risk management system for
predicting in-hospital cardiac arrest or unplanned intensive care unit transfer in
patients admitted to general wards. \textit{Critical Care}. 2023;27:346.
doi:10.1186/s13054-023-04609-0.

\bibitem{ueno2020}
Ueno R, Xu L, Uegami W, Matsui H, Okui J, Hayashi H, et al. Value of laboratory
results in addition to vital signs in a machine learning algorithm to predict in
hospital cardiac arrest. \textit{PLoS One}. 2020;15:e0235835.

\bibitem{park2025}
Park H, Park CS. A machine learning approach for predicting in-hospital cardiac
arrest using single day vital signs, laboratory test results, and diagnosis
blocks. \textit{Annals of Laboratory Medicine}. 2025;45:209--217.
doi:10.3343/alm.2024.0315.

\bibitem{li2026}
Li Y, Lv L, Wang X. Early prediction of cardiac arrest based on time series vital
signs using deep learning: retrospective study. \textit{JMIR Formative Research}.
2026;10:e78484. doi:10.2196/78484.

\bibitem{deng2024}
Deng YX, Wang JY, Ko CH, Huang CH, Tsai CL, Fu LC. Deep learning based Emergency
Department In-hospital Cardiac Arrest Score for early prediction of cardiac arrest
and cardiopulmonary resuscitation in the emergency department.
\textit{BioData Mining}. 2024;17:52. doi:10.1186/s13040-024-00407-8.

\bibitem{lee2023}
Lee H, Yang HL, Ryu HG, Jung CW, Cho YJ, Yoon SB, Yoon HK, Lee HC. Real time
machine learning model to predict in-hospital cardiac arrest using heart rate
variability in intensive care. \textit{npj Digital Medicine}. 2023;6:215.

\bibitem{kataria2025wav2arrest}
Kataria S, Xiao R, Ruchti T, Clark M, Lu J, Lee RJ, Grunwell J, Hu X. Continuous
cardiac arrest prediction in intensive care using a photoplethysmography foundation
model. arXiv:2502.08612. 2025.

\bibitem{kataria2025wav2arrest2}
Kataria S, Fattahi D, Wang M, Xiao R, Clark M, Ruchti T, Mai M, Hu X. Wav2Arrest
2.0: Long horizon cardiac arrest prediction with time-to-event modelling, identity
invariance, and pseudo lab alignment. arXiv:2509.21695. 2025.

\bibitem{mckeen2025}
McKeen K, Oliva L, Masood S, Toma A, Rubin B, Wang B. ECG-FM: an open
electrocardiogram foundation model. \textit{JAMIA Open}. 2025;8:ooaf122.
doi:10.1093/jamiaopen/ooaf122.

\bibitem{pillai2024}
Pillai A, Spathis D, Kawsar F, Malekzadeh M. PaPaGei: open foundation models for
optical physiological signals. In: \textit{Proceedings of the Thirteenth
International Conference on Learning Representations (ICLR)}. 2025.

\bibitem{chen2025gpt}
Chen Z, Ding C, Kataria S, Yan R, Wang M, Lee RJ, Hu X. GPT-PPG: a GPT-based
foundation model for photoplethysmography signals. \textit{Physiological
Measurement}. 2025;46:055004.

\bibitem{hu2024siam}
Ding C, Guo Z, Chen Z, Lee RJ, Rudin C, Hu X. SiamQuality: a ConvNet-based
foundation model for photoplethysmography signals. \textit{Physiological
Measurement}. 2024;45:085004. doi:10.1088/1361-6579/ad6747.

\bibitem{saha2025pulse}
Saha M, Xu MA, Mao W, Neupane S, Rehg JM, Kumar S. Pulse-PPG: an open source field
trained photoplethysmography foundation model for wearable applications across
laboratory and field settings. arXiv:2502.01108. 2025.

\bibitem{abbaspourazad2023}
Abbaspourazad S, Elachqar O, Miller AC, Emrani S, Nallasamy U, Shapiro I.
Large-scale training of foundation models for wearable biosignals. In:
\textit{Proceedings of the Twelfth International Conference on Learning
Representations (ICLR)}. 2024.

\bibitem{edgar2024}
Edgar R, Scholte NTB, Ebrahimkheil K, Brouwer MA, Beukema RJ, Mafi Rad M, et al.
Automated cardiac arrest detection using a photoplethysmography wristband:
algorithm development and validation in patients with induced circulatory arrest.
\textit{Lancet Digital Health}. 2024;6:e201--e210.
doi:10.1016/S2589-7500(23)00249-2.

\bibitem{edgar2026shockable}
Edgar R, Scholte NTB, Ebrahimkheil K, Jansen CE, Beukema RJ, Brouwer MA, et al.
Automated cardiac arrest detection using wrist-worn photoplethysmography: external
validation in patients with induced shockable cardiac arrest.
\textit{Circulation: Arrhythmia and Electrophysiology}. 2026;19:e014708.
doi:10.1161/CIRCEP.125.014708.

\bibitem{edgar2026nonshockable}
Edgar R, Jansen CE, Pol LR, Ebrahimkheil K, van Kaam RC, Ronner E, et al.
Automated cardiac arrest detection using wrist derived photoplethysmography during
withdrawal of life sustaining treatment: a prospective clinical validation study.
\textit{Lancet Regional Health Europe}. 2026;67:101791.
doi:10.1016/j.lanepe.2026.101791.

\bibitem{shah2025}
Shah K, Wang A, Chen Y, Munjal J, Chhabra S, Stange A, et al. Automated loss of
pulse detection on a consumer smartwatch. \textit{Nature}. 2025;642:174--181.
doi:10.1038/s41586-025-08810-9.

\bibitem{kolk2023}
Kolk MZH, Deb B, Ruipérez Campillo S, Bhatia NK, Clopton P, Wilde AAM, et al.
Machine learning of electrophysiological signals for the prediction of ventricular
arrhythmias: systematic review and examination of heterogeneity between studies.
\textit{EBioMedicine}. 2023;89:104462.
doi:10.1016/j.ebiom.2023.104462.

\bibitem{ghasad2025}
Ghasad PP, Vegivada JVS, Kamble VM, Bhurane AA, Santosh N, Sharma M, Tan RS,
Acharya UR. A systematic review of automated prediction of sudden cardiac death
using ECG signals. \textit{Physiological Measurement}. 2025;46:01TR01.
doi:10.1088/1361-6579/ad9ce5.

\bibitem{he2026}
He S, Du M, Wang Z, Zang Y, Ning G, Pang S, et al. Artificial intelligence in
electrocardiogram signals for sudden cardiac death prediction: a systematic review
and meta analysis. \textit{Systematic Reviews}. 2026;15:28.
doi:10.1186/s13643-025-03033-5.

\bibitem{rcp2017news2}
Royal College of Physicians. \textit{National Early Warning Score (NEWS) 2:
Standardising the assessment of acute-illness severity in the NHS. Updated report
of a working party}. London: Royal College of Physicians; 2017.

\bibitem{goldberger2000}
Goldberger AL, Amaral LAN, Glass L, Hausdorff JM, Ivanov PC, Mark RG, et al.
PhysioBank, PhysioToolkit, and PhysioNet: components of a new research resource
for complex physiologic signals. \textit{Circulation}. 2000;101(23):e215--e220.
doi:10.1161/01.CIR.101.23.e215.

\bibitem{greenwald1986}
Greenwald SD. Development and analysis of a ventricular fibrillation detector.
M.S. thesis, MIT Department of Electrical Engineering and Computer Science; 1986.
(The Sudden Cardiac Death Holter Database, distributed through PhysioNet.)

\bibitem{johnson2016}
Johnson AEW, Pollard TJ, Shen L, Lehman LH, Feng M, Ghassemi M, et al.
MIMIC-III, a freely accessible critical care database. \textit{Scientific Data}.
2016;3:160035. doi:10.1038/sdata.2016.35.

\bibitem{yu2020pcgrad}
Yu T, Kumar S, Gupta A, Levine S, Hausman K, Finn C. Gradient surgery for
multi-task learning. In: \textit{Advances in Neural Information Processing
Systems 33 (NeurIPS)}. 2020:5824--5836.

\bibitem{hupextca2026}
Hup RG, Long X, Vullings R. MIMIC-III-Ext-CA: a MIMIC-III derived dataset of
cardiac arrests in photoplethysmographs. PhysioNet. 2026.
doi:10.13026/ec0n-y377.

\bibitem{mcsharry2003}
McSharry PE, Clifford GD, Tarassenko L, Smith LA. A dynamical model for
generating synthetic electrocardiogram signals. \textit{IEEE Transactions on
Biomedical Engineering}. 2003;50(3):289--294.
doi:10.1109/TBME.2003.808805.

\end{thebibliography}
\end{document}